\documentclass[preprint,11pt,a4paper,number,sort&compress,nopreprintline]{elsarticle}
\usepackage[T1]{fontenc}
\usepackage{lmodern}
\usepackage{amsmath,amssymb,bm,booktabs,array,tabularx,graphicx}
\usepackage[margin=25mm,top=24mm,bottom=25mm,footskip=13mm]{geometry}
\usepackage{microtype}
\usepackage{placeins}
\usepackage{xcolor}
\definecolor{links}{HTML}{114F73}
\usepackage[colorlinks=true,citecolor=links,linkcolor=links,urlcolor=links,bookmarksnumbered=true,pdfencoding=auto]{hyperref}
\hypersetup{pdfauthor={Satori Tsuzuki},pdftitle={A multi-GPU computational framework for controlled comparisons of mutual-friction closures in superfluid turbulence},pdfsubject={Computer Programs in Physics, manuscript v1.12}}
\journal{Computer Physics Communications}
\biboptions{sort&compress}
\renewcommand\arraystretch{1.1}
\IfFileExists{upquote.sty}{\usepackage{upquote}}{}
\ifdefined\pdfimageresolution\pdfimageresolution=72\fi
\newcommand{\plotnote}[1]{\unskip\space{\footnotesize\textit{#1}}}
\begin{document}
\begin{frontmatter}
\title{A multi-GPU computational framework for controlled comparisons of mutual-friction closures in superfluid turbulence}
\author{Satori Tsuzuki\corref{cor}}
\cortext[cor]{Corresponding author. ORCID: \href{https://orcid.org/0000-0001-7026-2282}{0000-0001-7026-2282}.}
\ead{tsuzuki.satori@mail.u-tokyo.ac.jp}
\address{Research Center for Advanced Science and Technology, The University of Tokyo,\\4-6-1 Komaba, Meguro-ku, Tokyo 153-8904, Japan}

\begin{abstract}
\linespread{1.13}\selectfont
Different mutual-friction laws can predict nearly the same decay of kinetic
energy in superfluid helium yet produce different vorticity fields.
We present a multi-GPU Fourier pseudospectral solver that isolates
the effect of the friction law on the motion of each fluid.
For a single pair of initial velocity fields with nonzero slip, we match
the frictional dissipation rate on a reference grid. We then evolve
the fields independently under directional
Hall--Vinen friction, local linear drag and cubic Gorter--Mellink friction.
At dimensionless time $t=10$, cubic friction leaves $4.46\%$ more
mixture kinetic energy than directional friction on both $512^3$ and
$1024^3$ grids. Increased viscous dissipation offsets two thirds of
the reduction in frictional loss. Yet normal-fluid enstrophy is $49.2\%$
higher. The normal fluid retains $21.8\%$ more energy and its
energy-weighted mean squared wavenumber is $22.5\%$ higher.
At $t=2.5$, normal-fluid enstrophy is already $18.9\%$ higher despite $0.60\%$
less normal-fluid energy. Halving the time step at $512^3$ reduces
the final normal-fluid enstrophy contrast by 0.0134 percentage points on each
of two GPU systems. An independent finite-difference solver checks
short trajectories. In a forced benchmark, median absolute relative
differences from six digitized reference curves are below $6\%$ on shells
4--16, but reach $25$--$27\%$ for friction work on shells 17--32.
At $2048^3$, doubling the GPU count from 128 to 256 speeds up the
solver loop for directional friction by a factor of 1.58.
Readers can reproduce the numerical comparisons from the saved data
without a GPU.
\end{abstract}
\end{frontmatter}
\clearpage
\section*{Program summary}
\begingroup\small
\setlength{\parindent}{0pt}
\setlength{\parskip}{5pt}
\textbf{Program title:} Multi-GPU HVBK two-fluid computational framework, version 0.1.10.

\textbf{CPC Library link to program files:} To be added by the Technical Editor.

\textbf{Licensing provisions:} BSD-3-Clause.

\textbf{Programming languages:} C++17, CUDA C++, Python~3.9 or later and Bash.

\textbf{Supplementary material:} The software includes the English
\emph{HVBK Technical Manual v1.0} and worked examples. A separate
numerical companion (revision~4) provides the data and scripts to
reproduce seven quantitative figures and check the Miyabi-G test
results without a GPU.

\textbf{Nature of problem:} In turbulent helium~II, mutual friction exchanges momentum between the
normal fluid and the superfluid. Models that dissipate energy at the same
initial rate can do different amounts of work on each fluid. To identify which
scales of motion are sensitive to the model, one must follow both velocity
fields under each law and distinguish the resulting differences from the
effects of spatial and temporal resolution.

\textbf{Solution method:} A distributed Fourier pseudospectral solver advances
both incompressible velocity fields. A single executable selects directional
Hall--Vinen friction, local linear drag or cubic Gorter--Mellink friction at
run time. A common initialization and calibration procedure fixes the initial
fields and frictional dissipation rate. The solver records the work on each
fluid and spectra of energy, enstrophy and relative motion. An independent
staggered finite-difference solver provides a check on short trajectories.
Separate drivers support forced turbulence, analytical tests and comparisons
with laboratory data.

\textbf{Additional comments and restrictions:} The solver assumes a
three-dimensional periodic domain and constant component densities.
It evolves coarse-grained velocities and does not resolve individual
quantized vortices. Parallel simulations use Linux, CUDA, cuFFT and MPI.
The pseudospectral solver supports transfers through host memory as well
as direct transfers between GPU buffers with a compatible MPI library.
The production studies used NVIDIA GH200 and A100 GPUs. ParaView reads
the optional VTK output. The numerical companion uses NumPy for analysis
and Matplotlib for plotting.

\textbf{Running time:} At $2048^3$ on 256 GH200 GPUs, one update with
directional friction took 0.636~s in the timed loop and 0.835~s on average
over 20\,000 production updates including output and restarts.
\par\endgroup

\section{Introduction}\label{sec:intro}

Two models of mutual friction can predict almost the same decay of
kinetic energy in helium~II. How closely must they then agree on the
motion of the normal fluid and the superfluid? Mutual friction exerts
equal and opposite forces on the two fluids, but the forces act at
different velocities. The net loss of kinetic energy alone tells us
neither how much work friction does on each fluid nor which scales
of motion change most when we change the force law.

At scales well above the mean intervortex spacing, the superfluid
vorticity measures net circulation per unit area. Oppositely oriented
vortices can cancel in this average even when their total length is
large. In the Hall--Vinen--Bekharevich--Khalatnikov (HVBK) description,
Hall--Vinen friction distinguishes slip parallel and perpendicular
to the local vorticity~\cite{hallvinen1956,townsend1963}.
An isotropic drag can instead depend on the vorticity magnitude or
on the relative speed, as in the cubic Gorter--Mellink
law~\cite{gorter1949}. The forces can therefore differ locally even when the
net losses agree.

To isolate the effect of the force law, we must specify which features
of the flow to hold fixed.
Peralta et al.~\cite{peralta2008} compared Hall--Vinen and
Gorter--Mellink friction in spherical Couette flow at fixed geometry
and rotation rates. Their Stokes initial condition gives both fluids
the same velocity. We study freely decaying turbulence with a
\emph{nonzero} initial velocity difference, or slip. This allows us
to prescribe a common, positive initial frictional dissipation rate.
With the same initial fields and diffusivities, the three closures
then predict the same initial rate of change of the mixture energy
on the calibration grid. The rates for the individual fluids can differ.

Other comparisons address distinct questions (Table~\ref{tab:landscape}).
Roche et al.~\cite{roche2009} held the power input per unit mass
fixed across temperatures in forced turbulence. Biferale
et al.~\cite{biferale2018} used a spatially uniform friction frequency.
With local drag, Zhang et al.~\cite{zhang2023} found that superfluid
gradient statistics were particularly sensitive to resolution.
In runs R1 and R9 of Verma et al.~\cite{verma2023}, the temperature
and friction coefficients agree, but the forcing and normal-fluid
viscosity differ. Polanco et al.~\cite{polanco2025,polanco2025data}
varied temperature and Reynolds number independently. Comparing
spectra across these studies would mix the effects of the closure
with those of the flow conditions and numerical resolution.

\begin{table}[!t]
\caption{Selected two-fluid calculations and public software for
superfluid dynamics. The examples describe the cited studies and
documented applications, not the limits of each program.}
\label{tab:landscape}\par\vspace{5pt}
\centering
\begingroup
\small
\setlength{\tabcolsep}{5pt}
\renewcommand{\arraystretch}{1.04}
\begin{tabularx}{\linewidth}{@{}>{\raggedright\arraybackslash}p{.222\linewidth}
 >{\raggedright\arraybackslash}p{.307\linewidth}
 >{\raggedright\arraybackslash}X@{}}
\toprule
\textbf{Study} & \textbf{Flow and friction law} & \textbf{Design of the comparison}\\
\midrule
Peralta et al.~\cite{peralta2008} &
Spherical Couette flow; Hall--Vinen and Gorter--Mellink forces &
Compare torque and circulation at fixed rotation rates and geometry, starting from zero slip.\\[4pt]
Roche et al.~\cite{roche2009} &
Forced turbulence; local vorticity-dependent drag &
Compare velocity locking across temperatures at fixed power input per unit mass.\\[4pt]
Biferale et al.~\cite{biferale2018} &
Coflow; uniform drag frequency set by the rms vorticity &
Vary temperature and examine velocity correlations and intermittency.\\[4pt]
Zhang et al.~\cite{zhang2023} &
Forced turbulence; drag set by local vorticity magnitude &
Vary density ratio and test derivative statistics on $512^3$ and $1024^3$ grids.\\[4pt]
Verma et al.~\cite{verma2023} &
Forced turbulence; directional friction with a reactive term &
Force the superfluid alone in R1 and both fluids in R9, with different normal-fluid viscosities.\\[4pt]
Polanco et al.~\cite{polanco2025,polanco2025data} &
Forced turbulence; local vorticity-dependent drag &
Separate temperature and Reynolds number effects. Data and Julia analysis scripts are available.\\
\midrule
\textbf{Software} & \textbf{Physical description} & \textbf{Documented application}\\
\midrule
HellFOAM~\cite{soulaine2015} &
Two-fluid model of heat transport in He~II &
Simulate a capillary and a model porous medium in the Gorter--Mellink regime.\\[4pt]
GHOST~\cite{rosenberg2020} &
Pseudospectral solvers including Gross--Pitaevskii &
Accelerate distributed Fourier transforms on GPUs for several evolution equations.\\[4pt]
VortexPasta.jl~\cite{polancoBiot2025} &
Quantized vortex filaments &
Compute filament motion with a prescribed normal velocity in the friction term.\\
\midrule
\textbf{Present work}\newline Version 0.1.10 &
Periodic two-fluid decay; directional, local linear and cubic friction &
Match initial dissipation at nonzero slip. Test how refining the grid and time step changes the differences between laws.\\
\bottomrule
\end{tabularx}
\endgroup
\end{table}

The choice of software also determines which degrees of freedom
respond to friction. HellFOAM models two-fluid heat
transport~\cite{soulaine2015}. GHOST includes a Gross--Pitaevskii
solver~\cite{rosenberg2020}, and VortexPasta.jl tracks individual
vortex filaments~\cite{polancoBiot2025}. FOUCAULT couples filaments
to an evolving normal fluid~\cite{galantucci2020}. At that level of
description, Kobayashi et al.~\cite{kobayashi2024} compared two
models of momentum transfer between filaments and the normal fluid.

We developed a multi-GPU solver to compare the three local laws
while allowing both continuum velocity fields to respond to each law.
Evaluating several forces along one stored trajectory would miss
how the forces change the slip and vorticity that determine subsequent
friction. Instead, we generate the same pair of initial fields for
each law, match the dissipation rate once on a $128^3$ grid and
advance three separate flows without refitting. At each resolution,
we change the friction law in one executable and keep the projection,
spectral filter, time step and process layout fixed. The solver
records the work on each fluid and the energy in each Fourier shell.

We test the numerical sensitivity of the \emph{differences between
closures} as well as that of each solution. An independent finite-difference
solver and a forced benchmark test the implementation
(Section~\ref{sec:vv}); a $2048^3$ run tests scaling and restart
(Section~\ref{sec:perf}). In Section~\ref{sec:decay} we compare each
isotropic law with directional friction on both $512^3$ and $1024^3$
grids and repeat the $512^3$ comparison at half the time step on two
GPU systems. From the saved budgets and spectra, readers can check why
the mixture energies remain close and bound the contribution of
initially unexcited shells to the difference in normal-fluid enstrophy.
The procedure in \ref{sec:recipe} requires no GPU for this analysis.
\FloatBarrier

\section{Governing equations and mutual-friction closures}
\label{sec:model}

\subsection{Momentum exchange and the energy budget}

We consider length scales on which each component of helium~II
admits a continuous velocity field~\cite{townsend1963}.
The normal fluid ($n$) and superfluid ($s$) occupy the same periodic box,
with constant densities $\rho_n,\rho_s>0$ and $\rho=\rho_n+\rho_s$.
Let $\boldsymbol Q$ denote the mutual-friction force per unit volume on
the normal fluid. The velocity $\boldsymbol u_a$ of each component
$a\in\{n,s\}$ obeys
\begin{equation}
 \partial_t\boldsymbol u_a+(\boldsymbol u_a\cdot\nabla)\boldsymbol u_a
 =-\nabla\pi_a+\nu_a\nabla^2\boldsymbol u_a
   +\frac{\sigma_a}{\rho_a}\boldsymbol Q+\boldsymbol f_a,
 \qquad \sigma_n=+1,\quad \sigma_s=-1 .
 \label{eq:momentum}
\end{equation}
The multipliers $\pi_n$ and $\pi_s$ enforce
$\nabla\cdot\boldsymbol u_n=\nabla\cdot\boldsymbol u_s=0$.
When we multiply Eq.~\eqref{eq:momentum} by $\rho_a$ and sum over both
components, the friction forces cancel in the total momentum balance.
The external accelerations
$\boldsymbol f_a$ vanish in the decay study.

The prescribed superfluid diffusivity $\nu_s$ represents effective
diffusion at resolved scales and can account for losses at smaller
scales~\cite{biferale2018,lvov2018}. It does not imply molecular
viscosity of the superfluid. We omit vortex tension and do not evolve
individual vortex lines, temperature or entropy. Here HVBK denotes the
directional friction law in this reduced model. In the baseline problem, time $t$ is dimensionless.
The reference length $\ell_{\rm ref}$ and speed $U_{\rm ref}$ give
$t_{\rm phys}=t\ell_{\rm ref}/U_{\rm ref}$,
$\nu_{a,\rm phys}=\nu_a\ell_{\rm ref}U_{\rm ref}$ and
$L_{\rm phys}=2\pi\ell_{\rm ref}$ for the standard cube.

Let $\langle\cdot\rangle$ denote an instantaneous volume average,
$\boldsymbol\omega_a=\nabla\times\boldsymbol u_a$ and
$\boldsymbol w=\boldsymbol u_n-\boldsymbol u_s$. We define
\[
 E_a=\tfrac12\langle|\boldsymbol u_a|^2\rangle,\qquad
 Z_a=\tfrac12\langle|\boldsymbol\omega_a|^2\rangle,\qquad
 E_\rho=\rho_n E_n+\rho_s E_s .
\]
Here $E_a$ is kinetic energy per unit mass of component $a$ and
$E_\rho$ is mixture kinetic energy per unit volume. Taking the scalar
product of Eq.~\eqref{eq:momentum} with $\rho_a\boldsymbol u_a$,
summing over both components and averaging over the periodic box gives
\begin{equation}
 \frac{dE_\rho}{dt}=I-D_\nu-D_f,\qquad
 I=\sum_a\rho_a\langle\boldsymbol u_a\cdot\boldsymbol f_a\rangle,\quad
 D_\nu=2\sum_a\rho_a\nu_a Z_a,\quad
 D_f=-\langle\boldsymbol w\cdot\boldsymbol Q\rangle .
 \label{eq:energy-balance}
\end{equation}
The friction powers $P_n=\langle\boldsymbol u_n\cdot\boldsymbol Q\rangle$
and $P_s=-\langle\boldsymbol u_s\cdot\boldsymbol Q\rangle$ sum to
$-D_f$. Either fluid can gain energy at the expense of the other.
The solver also records the symmetric exchange $X_{\rm sym}=(P_s-P_n)/2$.

\subsection{Three local laws and a separate global prescription}

The three local laws use different combinations of slip and vorticity.
With $W=|\boldsymbol\omega_s|+\epsilon_\omega$,
$\boldsymbol h=\boldsymbol\omega_s/W$ and $V=|\boldsymbol w|+\epsilon_w$,
their force densities are
\begin{align}
 \boldsymbol Q_{\rm HVBK}
 &=\rho_s W\big[B\boldsymbol h\times(\boldsymbol h\times\boldsymbol w)
                 +B'\boldsymbol h\times\boldsymbol w\big],
 \label{eq:hvbk-force}\\
 \boldsymbol Q_{\rm lin}
 &=-g\rho_s\alpha_{\rm eff} W\boldsymbol w,
 \label{eq:linear-force}\\
 \boldsymbol Q_{\rm GM}
 &=-A V^{m-1}\boldsymbol w .
 \label{eq:gm-force}
\end{align}
The regularization constants are $\epsilon_\omega=10^{-12}$ and
$\epsilon_w=10^{-20}$ in simulation units. In our Hall--Vinen
convention~\cite{hallvinen1956}, no further factor of $1/2$ multiplies
Eq.~\eqref{eq:hvbk-force}. The local loss is
\begin{equation}
 -\boldsymbol w\cdot\boldsymbol Q_{\rm HVBK}
 =\frac{\rho_s B}{W}|\boldsymbol\omega_s\times\boldsymbol w|^2 .
 \label{eq:directional-loss}
\end{equation}
Only transverse slip contributes to this loss. The $B'$ term can change
the direction of the slip and hence its subsequent evolution, although
its instantaneous contribution to Eq.~\eqref{eq:directional-loss} vanishes.
The local linear law retains the vorticity magnitude but damps slip in
all directions; it is linear in $\boldsymbol w$ at fixed $W$ only.
The Gorter--Mellink (GM) law~\cite{gorter1949} weights large slip
preferentially for $m>1$ and has no explicit vorticity dependence.
Its coefficient $A$ includes all density factors. For nonnegative
dissipative coefficients each law gives $D_f\geq0$.

To study a different class of models~\cite{biferale2018,muller2022},
the \texttt{periodic} and \texttt{muller} benchmarks also implement
\begin{equation}
 \boldsymbol Q_{\rm glob}=-\rho_s\alpha\sqrt{Z_s(t)}\,\boldsymbol w .
 \label{eq:global-drag}
\end{equation}
The \texttt{global-rms} multiplier is uniform in space but evolves with the flow. In this
convention $\sqrt{Z_s}$ is the vector vorticity RMS divided by $\sqrt{2}$.
This prescription is distinct from the three local laws compared in
the decay study.

\subsection{Matching the initial loss}

Two velocity fields with the same correlation can still differ in
amplitude. For nonzero vector RMS speeds $U_a=\sqrt{2E_a}$, the
slip energy and the velocity correlation satisfy
\begin{equation}
 E_w=\tfrac12 w_{\rm rms}^2
 =E_n+E_s-U_nU_s C_{ns},\qquad
 C_{ns}=\frac{\langle\boldsymbol u_n\cdot\boldsymbol u_s\rangle}{U_nU_s}.
 \label{eq:slip}
\end{equation}
Here $w_{\rm rms}=\sqrt{\langle|\boldsymbol w|^2\rangle}$ includes all three
Cartesian components. We therefore prescribe the same pair of initial velocity fields for
all three laws and match the initial frictional dissipation rate.
In the $2\pi$ cube we populate modes with integer indices
$0<|\boldsymbol m|\leq k_c=12$. Each shell
$j=\lfloor|\boldsymbol m|+1/2\rfloor$ receives a fraction
$q_j\propto j^4\exp[-2(j/k_0)^2]$ of the energy, with $k_0=4$ and
$\sum_j q_j=1$. Using the mode indices and seed 20260906, we
generate two solenoidal Gaussian fields, orthogonalize them within
each shell and scale them to unit RMS with these shell weights.
At each populated mode $\boldsymbol k$, let $\boldsymbol a$ and
$\boldsymbol b$ denote the two Fourier coefficients. We set
\begin{equation}
 \widehat{\boldsymbol u}_n(\boldsymbol k,0)=U_n(0)\boldsymbol a,\qquad
 \widehat{\boldsymbol u}_s(\boldsymbol k,0)=U_s(0)
 \left(c\boldsymbol a+\sqrt{1-c^2}\,\boldsymbol b\right).
 \label{eq:paired-initial}
\end{equation}
Here $U_n(0)=0.50$, $U_s(0)=0.45$ and $c=0.95$, giving
$E_w(0)=0.0125$ before any discrete projection.
The construction fixes the correlation in every populated shell independently of
the partition of the grid. It does not initialize a stationary ensemble.

We take the directional law as the reference, using the same
$B=0.05$ and $B'=0.15$ as in the short-time comparison with finite
differences (Section~\ref{sec:vv-grid}). This choice retains both
dissipative and reactive forces. We keep the ratio $B'/B=3$ fixed. The loss on a
prescribed velocity pair cannot determine $B'$ [Eq.~\eqref{eq:directional-loss}]. On the $128^3$
reference grid the directional law gives the target
$D_*=D_f(0)=1.5753397974239001\times10^{-4}$.
Writing $\langle\cdot\rangle_0$ for a volume average on this field, we set
\begin{equation}
 \alpha_{\rm eff}=\frac{D_*}{g\rho_s\langle W|\boldsymbol w|^2\rangle_0},
 \qquad
 A=\frac{D_*}{\langle V^{m-1}
                      |\boldsymbol w|^2\rangle_0}.
 \label{eq:calibration}
\end{equation}
For $g=1$ and $m=3$, the linear loss depends on the vorticity-weighted
second moment of slip and the GM loss depends predominantly on its fourth moment. We retain these coefficients across grids and both
discretizations. With identical fields and diffusivities, $D_\nu(0)$
is also fixed. Hence the initial slope of $E_\rho$ is the same on
the reference grid. Only the sum $P_n(0)+P_s(0)$ is prescribed;
the two powers separately and the subsequent decay are predictions.

\section{Numerical methods}
\label{sec:numerics}

\subsection{Fourier pseudospectral evolution}

The pseudospectral (PS) method evolves both velocities in double
precision. For a mode with integer indices $m_i$ in a box of lengths
$L_i$, write $k_i=2\pi m_i/L_i$. On even grids the derivative vector
$\boldsymbol k_d$ sets each Nyquist component to zero to preserve
Hermitian symmetry for odd derivatives. Diffusion uses $|\boldsymbol k|^2$.
We eliminate the pressure gradient using the projection
\begin{equation}
 \mathsf P=\mathsf I-
 \frac{\boldsymbol k_d\boldsymbol k_d^{\mathsf T}}{|\boldsymbol k_d|^2}
 \quad(\boldsymbol k_d\ne0),\qquad
 \mathsf P=\mathsf I\quad(\boldsymbol k_d=0).
 \label{eq:leray}
\end{equation}
The mask $\mathsf M$ retains $|m_i|\leq\lfloor N_i/3\rfloor$ in each
direction of an $N_1\times N_2\times N_3$ grid. Its support is rectangular,
even when the diagnostics collect modes in spherical shells.

We compute the curl spectrally and form $\boldsymbol u_a\times
\boldsymbol\omega_a$ and $\boldsymbol Q$ on the physical grid without
padding. With hats denoting Fourier-series coefficients, we define
\begin{equation}
 \boldsymbol N_a=\mathsf P\mathsf M
        \widehat{\boldsymbol u_a\times\boldsymbol\omega_a},
 \qquad
 \boldsymbol F_a=\frac{\sigma_a}{\rho_a}\mathsf P\mathsf M
        \widehat{\boldsymbol Q}+\mathsf P\mathsf M\widehat{\boldsymbol f}_a .
\end{equation}
We explicitly zero the mean of $\boldsymbol N_a$ but retain the mean
friction, which can transfer momentum. Both components use one projected
force density. The two-thirds filter suppresses aliasing of the quadratic
advection term; it cannot guarantee alias-free evaluation of the
regularized direction, vorticity magnitude or cubic drag.

Let $d_a=\nu_a\Delta t|\boldsymbol k|^2/2$. With superscripts
denoting time steps, the update on retained modes is
\begin{equation}
 \begin{aligned}
 (1+d_a)\widehat{\boldsymbol u}_a^{j+1}
 &=(1-d_a)\widehat{\boldsymbol u}_a^j+
   \Delta t\,(\boldsymbol H_a^j+\boldsymbol F_a^j),\\
 \boldsymbol H_a^0&=\boldsymbol N_a^0,\qquad
 \boldsymbol H_a^j=\tfrac32\boldsymbol N_a^j-\tfrac12\boldsymbol N_a^{j-1}
 \quad(j\geq1).
 \end{aligned}
 \label{eq:cnab}
\end{equation}
We filter and project the updated velocities again. We use
Crank--Nicolson for diffusion and, after the first step, two-step
Adams--Bashforth for advection. Friction and any imposed forcing enter once at the current
time. Consequently the coupled scheme can be first order in time,
even when advection and diffusion separately exhibit second-order
convergence. Restarting requires the preceding rotational term, not the
preceding total right-hand side.

\subsection{Shell sums and component correlations}

For a real-to-complex transform along the third axis, let $h_{\boldsymbol k}$
be one on the zero plane and on the Nyquist plane when present, and two elsewhere.
The Fourier coefficients $\widehat{\boldsymbol u}_a$ (denoted by
$\boldsymbol U_a$ in the manual's shell sums) equal the unnormalized
forward transform divided by the number of grid points. For the stored modes
$S_j$ in a shell of
width $\Delta k=\min_i(2\pi/L_i)$ and nearest-integer index
$j=\lfloor|\boldsymbol k|/\Delta k+1/2\rfloor$, the shell centre is
$k_j=j\Delta k$. In the $2\pi$ cube $k_j=j$. We compute
\begin{align}
 E_a(j)&=\tfrac12\sum_{S_j}h_{\boldsymbol k}
                 |\widehat{\boldsymbol u}_a|^2,\qquad
 Z_a(j)=\tfrac12\sum_{S_j}h_{\boldsymbol k}
                 |i\boldsymbol k_d\times\widehat{\boldsymbol u}_a|^2 ,
 \label{eq:spectra}\\
 E_{ns}(j)&=\tfrac12\sum_{S_j}h_{\boldsymbol k}\,
       \operatorname{Re}\big(\widehat{\boldsymbol u}_n^*\cdot
                             \widehat{\boldsymbol u}_s\big).
 \label{eq:cross-spectrum}
\end{align}
The slip spectrum is $E_w(j)=E_n(j)+E_s(j)-2E_{ns}(j)$. Each shell
contains a sum over modes. Summing over shells recovers the volume
averages, with $\sum_j E_{ns}(j)=\langle\boldsymbol u_n\cdot\boldsymbol u_s\rangle/2$. Using the modewise curl avoids approximating $Z_a(j)$ by
$(j\Delta k)^2E_a(j)$, which assigns one wavenumber to all modes in a shell.

\subsection{An independent staggered finite-difference method}

The finite-difference (FD) method provides a check with different
spatial operators and time integration. Pressure, velocities and
vorticities reside at cell centres, faces and edges, respectively.
Following the principle of preserving discrete adjoint
relations~\cite{verstappen2003}, we pair the fourth-order gradient $G$
with $D=-G^*$ for the divergence. In one direction of spacing $h$,
\begin{equation}
 (Gp)_\ell=\frac{27(p_\ell-p_{\ell-1})-(p_{\ell+1}-p_{\ell-2})}{24h}.
\end{equation}
The pressure Laplacian $DG$ also supplies the scalar stencil for
each viscous term. Conservative advection combines flux differences
over one and three grid intervals with weights $9/8$ and $-1/8$,
respectively. The advecting velocity is interpolated to the staggered
flux locations and the transported component is averaged over each
link. This gives zero net advective work for a discretely solenoidal
field before time discretization.

Friction poses a separate problem: the three slip components do not
share a grid point. A fourth-order midpoint map $J$ with weights
$(-1,9,9,-1)/16$ interpolates each face velocity to the cell centre.
The edge curl is interpolated along the two transverse axes. After
evaluating the cell force $\boldsymbol Q_c$, we return it to the faces
with $J^*$. For the discrete volume-mean inner product this gives
\begin{equation}
 \langle\boldsymbol u_n-\boldsymbol u_s,J^*\boldsymbol Q_c\rangle
 =\langle J\boldsymbol u_n-J\boldsymbol u_s,\boldsymbol Q_c\rangle .
 \label{eq:fd-work}
\end{equation}
Thus the force does the same work at the faces as at the evaluation
points. This dissipation is semidefinite: the interpolation annihilates
a Nyquist oscillation in the interpolation direction.

The three-stage, third-order strong-stability-preserving Runge--Kutta
method advances advection, diffusion and the coupled friction explicitly.
At each stage we project the provisional velocity of each fluid $\boldsymbol v$ by solving
$-DG\phi=-D\boldsymbol v$ on the zero-mean subspace and subtracting
$G\phi$. The conjugate-gradient iteration stops when the RMS residual reaches
$\max(10^{-14},10^{-12}\|D\boldsymbol v\|_{\rm rms})$ or reports failure if it has not reached this tolerance after
2000 iterations. We also recompute the true residual. The six
elliptic solves per step enforce incompressibility.

For comparisons we sample the common initial Fourier coefficients at
the staggered positions, project with the FD operators and retain the
result without renormalization. Removing the face phases before spectral
comparison prevents a half-cell offset from appearing as a physical
discrepancy. Since the two methods also treat time differently, their
difference alone cannot isolate spatial truncation error.

\subsection{Analysis of archived data}\label{sec:analysis-methods}

Python scripts integrate the terms in each component's energy budget
over time, sum spectral contributions over selected wavenumber shells
and compare the simulation results with reference values digitized
from published figures.

The schematic in Fig.~\ref{fig:pencils} was drawn separately with
Matplotlib to illustrate how data are distributed across processes
during a parallel FFT. The analysis scripts use Matplotlib to generate
the quantitative plots in Figs.~\ref{fig:r1}--\ref{fig:history} and
\ref{fig:contrast}--\ref{fig:forcing} from the archived data.
The author used OpenAI's ChatGPT (6.3 Astra Pro) and Codex to help
write and revise the Python code for data analysis and plotting.

Readers can reproduce the analysis locally by running the archived
Python script \mbox{\nolinkurl{reproduce.py}} as described in \ref{sec:recipe}.
By default, the script verifies the input file checksums and regenerates
17 CSV tables and the seven quantitative figures in this paper.
It checks that the numerical values in the regenerated tables agree
with the archived values within the specified tolerances.

\section{Software architecture and implementation}\label{sec:software}

\subsection{Selecting a closure and running the solver}

The \emph{Multi-GPU HVBK two-fluid computational framework} (version~0.1.10)
separates the choice of friction law from the distribution of the velocity
fields. The baseline PS solver has two builds. S4D produced the
paired decays and time-step comparisons. The public PS driver uses S4G, which also
computes enstrophy spectra from the curl of each Fourier mode.
In the S4G configuration, the variable
\texttt{S4G\_MODEL} selects \texttt{hvbk}, \texttt{linear} or \texttt{gm}.
The user sets this variable in the file passed to \verb|ps --config|.
A single CUDA kernel evaluates the selected law at each grid point. In
particular, switching the closure does not require a different Fourier
transform, pressure projection or diagnostic routine. The FD
implementation evaluates the forces independently and includes its
own PS reference executable for tests initialized from common Fourier
coefficients.

Two additional PS implementations serve three study drivers. The
\texttt{verma} driver uses controlled power input to the superfluid and
records spectral transfers. The \texttt{periodic} and \texttt{muller}
drivers share solver sources that support instantaneous global drag and
frozen random forcing. The latter features can be enabled separately,
so that a shear-wave test can isolate the drag without injecting energy.
The run records identify the solver and build as well as the physical
parameters for each study.

The \emph{HVBK Technical Manual v1.0} starts with a CPU example and
gives separate instructions for the GPU solvers and benchmark studies.
From the software root, the commands
\begin{verbatim}
bash hvbk.sh verify
bash hvbk.sh benchmark selfcheck
\end{verbatim}
check the distribution against its manifest, run the benchmark
tests and recompute selected statistics from stored data. On a Linux host the
full \texttt{host-check} procedure passed all 29 suites without
skips. These comprised 616 tests in 28 suites, including the 47
benchmark tests, and a separate check of archived benchmark metrics.
The full check used a C++17 compiler, NumPy, Matplotlib, Pillow, VTK
and FFmpeg. \ref{sec:recipe} describes the separate analysis
of the paper data.

For a new simulation, the user specifies the allocation and storage paths
outside the source tree. The baseline \texttt{ps} and \texttt{fd} commands
read shell settings, whereas \texttt{benchmark configure} generates a
JSON configuration for the three studies. On Miyabi-G the PS workflow
checks a small validation suite, a pilot at the requested size, update
timings and checkpoint I/O before production. Separate planning and
submission commands allow the user to inspect the process grid and
storage requirements before requesting resources.

The two sets of $512^3$ time-step tests use the same PS solver
sources with different build and launch procedures. The site scripts
request one GPU per rank through PBS on Miyabi-G and PJM on
Wisteria-A (Aquarius). Both use point-to-point MPI transfers with
device buffers. Porting the solver in this case required adapting
the job scripts and toolchain, without changing the friction kernels
or the time integrator.

\subsection{Distributed transforms and local work}

The PS solver keeps the two velocity fields in double precision in
Fourier space. Within one evaluation it reuses the physical velocities
and vorticities for the rotational terms, mutual friction and diagnostics.
Advancing or restoring the state invalidates these cached arrays. Computing
the common friction force once requires only three forward scalar
transforms for this term, irrespective of the two density factors used
to form the accelerations.

\begin{figure}[tbp]
\centering
\includegraphics[width=0.91\linewidth,trim=0 8bp 0 12bp,clip]{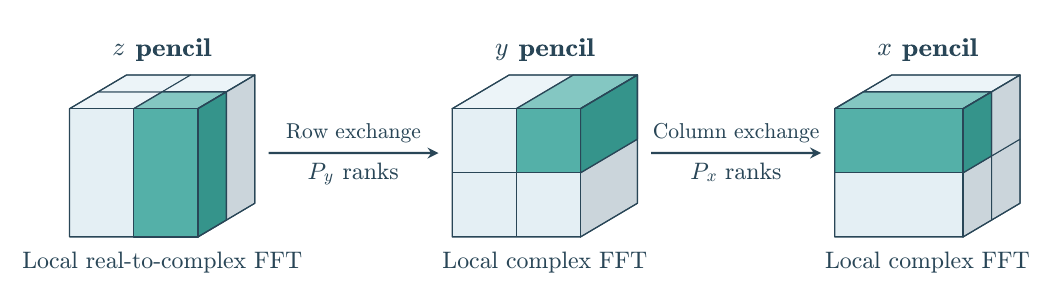}
\caption{Data distribution for one forward transform on an illustrative
$2\times2$ process grid. Shading identifies a representative local array in each layout;
the local FFT acts along its full-length axis. The three boxes depict
array ownership rather than physical aspect ratios. The real transform
stores only the nonredundant half along $z$. For $P_y=1$ the first
exchange is local.}
\label{fig:pencils}
\end{figure}

Figure~\ref{fig:pencils} shows the two exchanges required for a
distributed three-dimensional fast Fourier transform (FFT).

The pencil decomposition assigns MPI
ranks to a $P_x\times P_y$ grid. Each rank starts with a rectangular
subset of the $xy$ plane and complete lines along $z$. A forward transform
performs local real-to-complex transforms along $z$, redistributes data
within process rows to assemble complete $y$ lines, and transforms those
lines. A second redistribution within columns assembles complete $x$ lines
for the final transform. The inverse reverses this sequence. Local
transforms use cuFFT. GPU kernels pack and unpack the messages for
either \texttt{MPI\_Alltoallv} or nonblocking point-to-point transfers
followed by completion waits. MPI can operate on pinned host buffers or,
after a capability check, directly on device pointers.

The FD solver instead exchanges three layers of data across the six faces
of each Cartesian subdomain. It uses host buffers for MPI and retains the
conjugate-gradient vectors on the host. Applying a CUDA stencil therefore
requires transfers in both directions. This design provides an independent
numerical comparison; the large-grid timings below concern the PS solver.

\subsection{Restart state and visualization output}

Restarting the PS calculation requires both the current velocity and the
previous rotational term for each component. Each rank writes its local portion
of these twelve complex arrays, avoiding a global gather. Once all
ranks have reported file sizes and checksums, the writer commits the
checkpoint by renaming the temporary directory. The reader checks the
physical parameters, time step, build, runtime and rank layout before
restoring the arrays and integration history. It does not repeat the
start-up step or redistribute a checkpoint to a new process grid.

Visualization has different storage requirements. A separate PS workflow
exports VTK files at selected times. Each snapshot contains both
velocities and the magnitude of their difference as
single-precision cell data. At $512^3$, these seven scalar fields occupy
3.5~GiB per snapshot before metadata. The ParaView script assembles the
pieces for the selected component and treats the cell centres as sampling
points without averaging. For $\boldsymbol{A}_a=\nabla\boldsymbol{u}_a$,
it extracts isosurfaces of the scalar invariant
\begin{equation}
 Q_a=\tfrac12\left(\|\boldsymbol{\Omega}_a\|_F^2-
                         \|\boldsymbol{S}_a\|_F^2\right),\qquad
 \boldsymbol{\Omega}_a=\tfrac12(\boldsymbol{A}_a-\boldsymbol{A}_a^{\mathsf T}),
 \qquad
 \boldsymbol{S}_a=\tfrac12(\boldsymbol{A}_a+\boldsymbol{A}_a^{\mathsf T}).
 \label{eq:qviz}
\end{equation}
The scalar $Q_a$ measures local rotation relative to strain.
The vector $\boldsymbol Q$ in Eq.~\eqref{eq:momentum} denotes the force density.
VTK uses nonperiodic finite differences here. The script removes one
sample at each exterior face after differentiation and colours each
surface by the magnitude of the interpolated velocity. Volume statistics
come from the solver, independently of these rendering choices.
The \texttt{ps-vtk-long}, \texttt{vtk-data} and \texttt{vtk-movie}
commands support a separate $64^3$ test. In this test the calculation
in version~0.1.6 supplied 21 saved times per component and closure;
version~0.1.7 processed these data into 126 ParaView images and six movies.

\section{Verification and comparison with reference data}
\label{sec:vv}

The mixture energy budget can balance even if the solver assigns the
wrong power to each component or reverses the reactive force. We first
test the force terms in isolation, then compare velocity fields from
the two discretizations. A comparison with an independent simulation
of a driven superfluid tests whether two implementations of the model
predict similar energy transfers. Finally, laboratory measurements
let us assess how well a periodic calculation initialized from a
single velocity variance predicts the subsequent decay.

\subsection{Checks that isolate the force terms}
\label{sec:force-tests}

Consider inviscid, unforced shear in a periodic $2\pi$ cube with
$(\rho_n,\rho_s)=(1/4,3/4)$. For
$\boldsymbol u_a=A_a(t)\sin(2z)\boldsymbol e_x$, advection vanishes and
$\sqrt{Z_s}=A_s$ for $A_s>0$. With $\alpha=1/4$ in
Eq.~\eqref{eq:global-drag} and $(A_n,A_s)=(7/4,3/4)$ initially,
conservation of the mass-weighted amplitude gives
\begin{equation}
 A_n+3A_s=4,\qquad \dot A_s=A_s(1-A_s),\qquad
 A_s(t)=\frac{1}{1+\exp(-t)/3}.
 \label{eq:vv-shear}
\end{equation}
The PS friction update advances the same mode by
$A_s^{j+1}=A_s^j+\Delta t\,A_s^j(1-A_s^j)$.
At $t=\ln 2$ on $64^3$, the maximum absolute difference between the
computed velocity and the field predicted by this recurrence was below
$9\times10^{-16}$ for 32, 64 and 128 steps. The corresponding values of
$|A_s-6/7|$ for the numerical amplitude were
$5.69\times10^{-4}$, $2.83\times10^{-4}$ and $1.41\times10^{-4}$.
The first-order error thus arises from the time discretization.

For cubic GM drag with $A=0.75$ and initial slip $w_0=0.7\sin z$
along $x$, the unregularized solution is $w=w_0(1+8tw_0^2)^{-1/2}$.
At $t=0.25$ on $64^3$, the relative $L^2$ errors in slip were
$0.00589$, $0.00290$ and $0.00144$ for 16, 32 and 64 steps,
respectively. For local linear drag, shear proportional to $\sin z$
gives a force proportional to $|\cos z|\sin z$ as $\epsilon_\omega$
tends to zero. We recovered the first sine coefficient of this
profile from one update. Its absolute deviation from $4/(3\pi)$
fell from $0.00411$ on $32^3$ to $0.000256$ on $128^3$, testing
quadrature at the cusps.

For HVBK we subtracted two one-step updates of the same turbulent
field with $B=0.7$ and $B'$ set to 0 and 0.35. The difference
reproduced the independently projected reactive increment with relative
$L^2$ errors of $5.22\times10^{-13}$ for the normal fluid and
$1.09\times10^{-12}$ for the superfluid. Reversing the sign of $B'$
would reverse this increment while preserving the initial dissipation.

\subsection{Refinement and comparison of the two solvers}
\label{sec:vv-grid}

For a manufactured field, the FD gradient, divergence, curl and
Laplacian converged at orders of 3.91 and 3.98 on successive grid
doublings from $16^3$ to $64^3$. We tested time integration separately
on a fixed $32^3$ grid with a single-fluid Taylor--Green vortex at
$\nu=1/1600$. For $\Delta t=0.02$, 0.01 and 0.005, the two successive
velocity differences at $t=10$ gave a temporal order of 3.007,
consistent with the third-order FD integrator.

For two-fluid decay, both solvers used the Fourier coefficients of
Eq.~\eqref{eq:paired-initial} and their own projections. After correcting
for the staggered phases, we compared the stored FD coefficients with the
PS solution at the \emph{same} grid size and time step.
Table~\ref{tab:vvhit} uses the Fourier $L^2$ norm including
conjugate modes, normalized by the PS norm for FD--PS comparisons
and by the finer solution norm for PS refinement.

\begin{table}[tbp]
\centering\small
\caption{Larger of the two componentwise relative velocity differences
at $t=0.1$ (fractions). For PS on $64^3$, let $d_c$ and $d_t$ denote
successive differences for $\Delta t=10^{-3}$, $5\times10^{-4}$ and
$2.5\times10^{-4}$; $p_t=\log_2(d_c/d_t)$. The PS grid comparison
$d_N$ ($64^3$ versus $128^3$) and both FD--PS comparisons use
$\Delta t=2.5\times10^{-4}$.}
\label{tab:vvhit}\par\vspace{5pt}
\begin{tabular*}{\linewidth}{@{\extracolsep{\fill}}lrrrrr@{}}
\toprule
&\multicolumn{3}{c}{PS, $|\boldsymbol m|\le15$}
&\multicolumn{2}{c}{FD--PS, $|\boldsymbol m|\le21$}\\
\cmidrule(lr){2-4}\cmidrule(l){5-6}
Closure & $d_t$ & $p_t$ & $d_N$ & $64^3$ & $128^3$\\
\midrule
HVBK & $3.17\times10^{-6}$ & 0.982 & $6.02\times10^{-6}$ &
$1.038\times10^{-3}$ & $7.36\times10^{-5}$\\
Local linear & $9.97\times10^{-7}$ & 1.188 & $2.10\times10^{-6}$ &
$1.045\times10^{-3}$ & $7.40\times10^{-5}$\\
GM & $1.20\times10^{-6}$ & 1.128 & $3.77\times10^{-8}$ &
$1.044\times10^{-3}$ & $7.40\times10^{-5}$\\
\bottomrule
\end{tabular*}
\end{table}

For each closure, doubling the resolution in each direction reduced
the FD--PS difference by a factor of about 14. Two grids alone cannot
establish the asymptotic order of convergence.

\paragraph{Grid refinement over the full decay}
We ran all three PS closures to $t=10$ on $512^3$ and $1024^3$ grids
at $\Delta t=5\times10^{-4}$. The MPI rank count increased from 8
to 64 with refinement. For each scalar diagnostic $q$ we compared
time series sampled at the same instants. The ratio
$\|q_{512}-q_{1024}\|_2/\|q_{1024}\|_2$ is the RMS difference
divided by the RMS of the finer series, with equal weight for each
sample. The 15 diagnostics, three closures and three intervals
($[0,10]$, $[2.5,5.5]$, $[8,10]$) give 135 comparisons. The largest
ratio was $0.15213\%$ for $X_{\rm sym}$ under HVBK on $[8,10]$.

For each saved spectrum we instead took the relative $\ell^2$ norm
over shells 0--170 at a single instant. Of 252 cross-grid comparisons (four
spectra, three closures, 21 times), the largest difference was
$0.01012\%$ for the slip energy spectrum under linear drag at $t=8.5$.

\paragraph{Time-step refinement at fixed resolution}
Friction enters Eq.~\eqref{eq:cnab} at the current time level.
A small difference between grids could therefore conceal a common
temporal error. We repeated each $512^3$ decay with steps
$h=5\times10^{-4}$ and $h/2$ on both Miyabi-G and Wisteria-A.
On each system one executable advanced all six runs on an
$8\times1$ process grid. We retained the same initial velocity pair,
friction coefficients and output times: 401 diagnostic samples at
intervals of 0.025 and 21 spectra at intervals of 0.5.

We used the same three time windows and divided each RMS difference
by the RMS at $h/2$. On each system the largest of the 135 ratios
was $0.2480\%$, again for $X_{\rm sym}$ under HVBK on $[8,10]$.
The absolute RMS difference was $9.25\times10^{-9}$ against a
reference RMS of $3.73\times10^{-6}$. For the two quantities central
to the closure comparison, $E_\rho$ and $Z_n$, the maxima were
$0.000518\%$ and $0.01085\%$, respectively.

For the four spectra $E_n$, $E_s$, $E_{ns}$ and $E_w$, the
largest relative $\ell^2$ difference was $0.0288\%$ for $E_n$
under HVBK at $t=10$. This maximum was the same to the precision
shown for shells 0--170 and for all 444 output bins. The latter
include oblique modes beyond the axial cutoff and empty bins.
The norm over a band does not measure the relative accuracy of
each weakly populated shell.

These tests measure sensitivity to resolution and time step for each
closure separately. Sections~\ref{sec:paired-grid} and~\ref{sec:paired-time}
test how refinement affects the differences \emph{between} closures.

\subsection{Transfer from a driven superfluid: the R1 benchmark}
\label{sec:r1}

Verma et al.~\cite{verma2023} forced only the superfluid in run R1.
Mutual friction therefore provides the only source of energy for the
normal fluid. R1 tests how the solver partitions frictional work as
well as how it distributes energy across scales. All reference
equation and panel numbers in this subsection refer to
\href{https://arxiv.org/abs/1905.01507v2}{arXiv:1905.01507v2}.
We digitized the six red curves in Fig.~2(a)--(f) of that preprint
from vector paths on logarithmic axes. The digitized values are approximate readings of the plots.

\paragraph{Reference parameters and numerical choices}
We used the $1.30$~K parameters of their Table~I:
$(\rho_n,\rho_s)=(0.045,0.955)$ and $(\nu_n,\nu_s)=(10^{-3},10^{-4})$.
Matching the two accelerations in their Eqs.~(1)--(2) requires
$\boldsymbol Q=(\rho_n\rho_s/\rho)\boldsymbol f_{\rm mf}$.
The corresponding coefficients in Eq.~\eqref{eq:hvbk-force} are
\[
 (B,B')=\frac{\rho_n}{2\rho}(1.526,0.616)=(0.034335,0.013860).
\]
The reference specifies constant power input in the first two shells.
For the 80 modes in $\mathcal F=\{\boldsymbol k:1\le|\boldsymbol k|^2\le6\}$ we use
\begin{equation}
 \widehat{\boldsymbol f}_s(\boldsymbol k)
 =\frac{0.03}{2E_{\mathcal F}}\,\widehat{\boldsymbol u}_s(\boldsymbol k),
 \qquad
 E_{\mathcal F}=\frac12\sum_{\boldsymbol k\in\mathcal F}
   |\widehat{\boldsymbol u}_s(\boldsymbol k)|^2 .
 \label{eq:vv-drive}
\end{equation}
The sum includes both signs of each wavevector. The acceleration
vanishes outside $\mathcal F$ and $\boldsymbol f_n=0$, giving
$I=0.02865$. We took 60\,000 steps on a $512^3$ grid at
$\Delta t=0.0009$. We chose the feedback rule and the initial
condition (Eq.~\eqref{eq:paired-initial} with the superfluid RMS
speed set to 0.55). The reference reports second-order Adams--Bashforth
time stepping; Eq.~\eqref{eq:cnab} uses it only for advection.

\paragraph{Averaging interval}
Viscous and frictional losses together accounted for $82.90\%$,
$98.57\%$ and $97.09\%$ of the input in three successive 18-unit
blocks. To reduce the influence of the initial energy buildup, we
excluded the first block and pooled the remaining two. Mean
$E_\rho$ still rose by $2.68\%$ from the second block to the third.
We compare finite-time averages without assuming either statistical
stationarity or identical averaging intervals in the two studies.

Over $[18,54]$, friction removed $17.65\%$ of the injected energy
from the superfluid, transferred $12.48\%$ to the normal fluid and
dissipated the remaining $5.17\%$. Total dissipation and energy
growth accounted for $97.83\%$ and $2.45\%$ of the input,
respectively. Their sum exceeded the input by $0.284\%$.
Bars denote trapezoidal time averages (4\,001 scalar and
401 spectral samples over this interval).

\paragraph{Energy and spectral moments: reference panels (a,b)}
Equation~\eqref{eq:spectra} includes a factor of $1/2$ and counts
both signs of each wavevector. Reference Eq.~(33) has no explicit
$1/2$. To check the normalization of the plotted spectra, we use
the same shell weights for both data sets. For $Y_a(j)$ equal to
the digitized energy or our $\overline E_a(j)$, define
$E_a^*=\sum_{j=1}^{170}Y_a(j)$ and
$Z_a^*=\sum_{j=1}^{170}j^2Y_a(j)$. We evaluate
\begin{equation}
 R_a(E,Z)=\frac{1}{\nu_a}\sqrt{\frac{2E}{3}}\sqrt{\frac{E}{Z}},
 \qquad \eta_a(Z)=\left(\frac{\nu_a^2}{2Z}\right)^{1/4}.
 \label{eq:r1moment}
\end{equation}
Here $\sqrt{2E/3}$ is the one-direction RMS speed under isotropy.
The Reynolds number $R_a$ uses the length $\sqrt{E/Z}$ for R1;
the M\"uller analysis in the software uses $\sqrt{5E/Z}$.
We take moments of the time-averaged spectra before forming ratios.

The digitized spectra give $R_n=30.16$ and $R_s=183.34$, close to
30 and 183 in reference Table~I. Halving the ordinates would give
21.33 and 129.64. We therefore use the plotted values directly.
On the same shells with the same weights, our estimates are 31.83
and 216.26, higher by $5.53\%$ and $17.95\%$, respectively
(Table~\ref{tab:r1}(a)). Our $E_s^*$ is $3.00\%$ higher and $Z_s^*$
is $23.75\%$ lower. Both increase $R_s\propto E_s^*/\sqrt{Z_s^*}$.
The differences do not isolate solver error or determine the
Fourier normalization and spectral mask used in the reference.

For our simulation, replacing $j^2\overline E_s(j)$ by
$\overline Z_s(j)$ on the same shells changes $R_s$ only from 216.26
to 216.11. Including all retained modes then gives $(R_n,R_s) =
(31.16,191.24)$, matching the full-field diagnostics in the release
to the precision shown. Oblique modes above shell 170 carry only
$0.267\%$ of the superfluid energy but $22.1\%$ of its enstrophy.
The normal-fluid shares are $0.0176\%$ and $3.92\%$, respectively.
The change in $R_s$ thus comes mainly from extending the sum beyond
the published range, with little effect from shell-centre weighting.

\begin{figure}[!t]
\centering
\includegraphics[width=\linewidth]{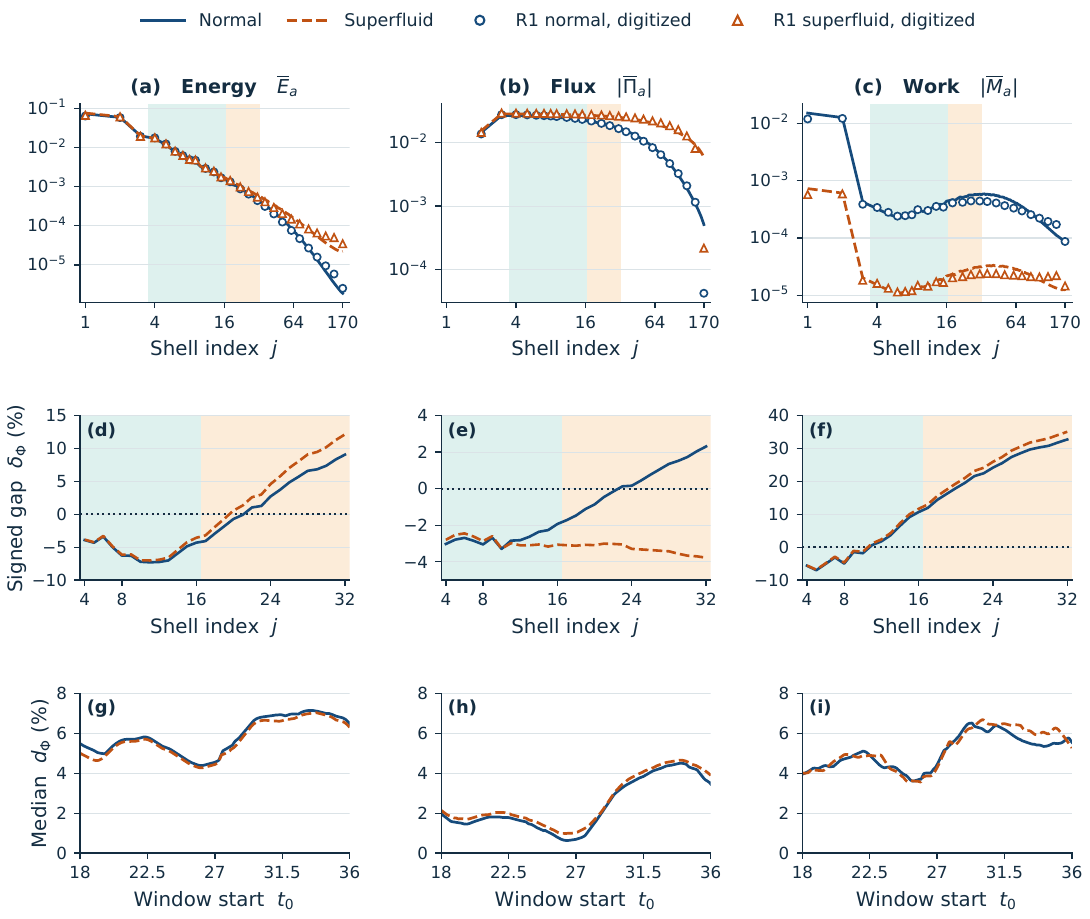}
\caption{Forced R1 benchmark on a $512^3$ grid. (a--c) Energy,
nonlinear flux and frictional work averaged over $[18,54]$ (lines)
and selected values digitized from Verma et al.~\cite{verma2023}
(symbols). The reference flux starts at shell 2. (d--f) Signed
relative differences on shells 4--16 (green shading) and 17--32
(orange shading). Dotted lines mark equality; vertical scales
differ. (g--i) Median absolute relative differences on shells
4--16 in sliding windows $[t_0,t_0+18]$ of one trajectory.\plotnote{Plotting code: \nolinkurl{plots.py}.}}
\label{fig:r1}
\end{figure}

\paragraph{Flux and friction work: reference panels (c--f)}
For a Fourier-space acceleration $\boldsymbol A$ define its shell work per
unit component mass by
\begin{equation}
 \mathcal W_a(j;\boldsymbol A)
 =\sum_{\boldsymbol k\in S_j}h_{\boldsymbol k}
  \operatorname{Re}\!\left[
  \widehat{\boldsymbol u}_a^*(\boldsymbol k)\cdot\boldsymbol A(\boldsymbol k)
  \right].
 \label{eq:r1work}
\end{equation}
For panels (c,d) we take $T_a(j)=\mathcal W_a(j;\boldsymbol N_a)$
and implement the high-pass integral in reference Eq.~(34) as
$\Pi_a(j)=\sum_{\ell\ge j}T_a(\ell)$. This includes shell $j$ and
all retained modes above it, but no forcing or friction.
For panels (e,f) we use
$M_a(j)=\mathcal W_a(j;\sigma_a\mathsf P\mathsf M
\widehat{\boldsymbol Q}/\rho_a)$, so that $\rho_a\sum_j M_a(j)=P_a$.
We average signed quantities before comparing $|\overline\Pi_a|$
and $|\overline M_a|$ with the positive ordinates. Those ordinates
alone do not specify the order of averaging and taking magnitudes.
In our 401 samples on shells 2--170, both fluxes and $M_n$ were
positive and $M_s$ was negative throughout. The two orders therefore
give identical results for our data in this range.

Reference Eq.~(35) lists $\boldsymbol u_n$ in both rows, whereas
the caption of panel (f) uses $\boldsymbol u_s$. With the same
velocity in both products, the forces in the two momentum equations
would give $\rho_s|M_s|/(\rho_n|M_n|)=1$ in every shell with nonzero
work. In the digitized curves this ratio is 1.004 at $j=4$ but
1.472 at $j=64$, with a median of 1.917 over $65$--$128$. The plot
thus supports using each component's own velocity, as required by
its kinetic-energy balance.

\paragraph{Choice of shells}
We compare the spectra over two octaves, $4\le j\le16$. The
lower endpoint is twice the highest forced shell index, leaving
shell 3 as a buffer. The two-octave width sets the upper endpoint
without fitting a transition. The reference flux decreases by
$17.5\%$ for the normal fluid and $3.9\%$ for the superfluid between
these endpoints, so the band need not represent a common inertial
range. We also test the effect of including shell 3 or shifting
the band up by one octave and report discrepancies through shell 170
(Table~\ref{tab:r1}).

For a time interval $\mathcal T$ and a band of shells $J$, let $\Phi\in\{\overline E_a,|\overline\Pi_a|,|\overline M_a|\}$. We report
both the signed relative difference from the digitized ordinate
$\Phi_{\rm ref}$ and the median absolute relative difference, in percent:
\begin{equation}
 \delta_\Phi(j,\mathcal T)=100\left[\frac{\Phi(j;\mathcal T)}{\Phi_{\rm ref}(j)}-1\right],
 \qquad d_\Phi(J,\mathcal T)=\operatorname*{median}_{j\in J}|\delta_\Phi(j,\mathcal T)|.
 \label{eq:r1discrepancy}
\end{equation}
Each integer shell contributes once. We fit no amplitude factor.
For work and flux, a positive $\delta_\Phi$ means a larger magnitude,
not a positive transfer of energy.

\newcommand{\RoneMoments}{%
Digitized curves & 1--170 & Shell centres & 30.16 & 183.34 & 1.802 & 0.429 \\
This work & 1--170 & Shell centres & 31.83 & 216.26 & 1.823 & 0.460 \\
This work & 1--170 & Spectral curl & 31.78 & 216.11 & 1.822 & 0.459 \\
This work & All & Spectral curl & 31.16 & 191.24 & 1.804 & 0.432 \\
}
\newcommand{\RoneMedians}{%
$[18,54]$ & 4--16 & 5.95 & 5.42 & 2.79 & 2.98 & 4.99 & 4.69 \\
 & 17--32 & 3.88 & 5.16 & 1.09 & 3.31 & 24.85 & 26.66 \\
 & 33--64 & 13.35 & 17.26 & 4.12 & 5.91 & 34.73 & 36.95 \\
 & 65--128 & 10.59 & 13.32 & 3.75 & 9.60 & 14.28 & 15.78 \\
 & 129--170 & 44.86 & 51.13 & 8.49 & 29.52 & 38.11 & 43.08 \\
\midrule
$[18,54]$ & 3--16 & 5.48 & 5.16 & 2.77 & 2.92 & 5.04 & 4.79 \\
 & 8--32 & 5.69 & 6.10 & 1.72 & 3.10 & 17.91 & 19.30 \\
\midrule
$[0,18]$ & 4--16 & 7.97 & 4.98 & 12.65 & 11.27 & 31.00 & 52.08 \\
$[18,36]$ & 4--16 & 5.48 & 5.00 & 1.97 & 2.14 & 3.95 & 4.02 \\
$[36,54]$ & 4--16 & 6.48 & 6.30 & 3.46 & 3.90 & 5.55 & 5.27 \\
}

\begin{table}[!t]
\centering\small\renewcommand{\arraystretch}{1.045}
\caption{R1 spectral comparison. (a) Rows 1 and 2 use the same
shells and weights. Row 3 uses the spectral curl for enstrophy;
row 4 also includes modes above shell 170. The factor 170 is
the axial cutoff of our solver. (b) Median absolute relative
differences from the digitized curves by band and time interval.}
\label{tab:r1}\par\vspace{5pt}
\textbf{(a) Reynolds numbers and resolution indicators (our data: $[18,54]$)}\par\smallskip
\begin{tabular*}{\linewidth}{@{\extracolsep{\fill}}lllrrrr@{}}
\toprule
Source & Shells & $Z$ evaluation & $R_n$ & $R_s$ & $170\eta_n$ & $170\eta_s$\\
\midrule
\RoneMoments
\bottomrule
\end{tabular*}
\par\medskip
\textbf{(b) Median absolute relative differences $d_\Phi(J,\mathcal T)$ (\%)}\par\smallskip
\begin{tabular*}{\linewidth}{@{\extracolsep{\fill}}llrrrrrr@{}}
\toprule
 & & \multicolumn{2}{c}{Energy $\overline E_a$} &
 \multicolumn{2}{c}{Flux $|\overline\Pi_a|$} &
 \multicolumn{2}{c}{Work $|\overline M_a|$}\\
\cmidrule(lr){3-4}\cmidrule(lr){5-6}\cmidrule(l){7-8}
Time $\mathcal T$ & Shells $J$ & $n$ & $s$ & $n$ & $s$ & $n$ & $s$\\
\midrule
\RoneMedians
\bottomrule
\end{tabular*}
\end{table}

\paragraph{Direction and size of the discrepancies}
On shells 4--16 over $[18,54]$, the six medians range from
$2.79\%$ to $5.95\%$, but the largest individual difference is
$11.63\%$. Both energies and both flux magnitudes lie below the
reference on all 13 shells. On the next 16 shells, 17--32, the
energy and flux medians remain below $5.2\%$, yet both work
magnitudes exceed the reference on every shell, with medians of
$24.85\%$ and $26.66\%$ (Fig.~\ref{fig:r1}(d--f)).
These signs persist in $[18,36]$ and $[36,54]$ separately.
Thus agreement in nonlinear flux alone would conceal a systematic
difference in the work of mutual friction.

\paragraph{Sensitivity to the band and sampling interval}
Including shell 3 changes each median for shells 4--16 by less than
0.5 percentage points. Shifting the band to 8--32 raises the two
work medians to $17.91\%$ and $19.30\%$, while both flux medians
remain below $3.2\%$. On shells 4--16, the energy medians rise from
$5.48\%$ and $5.00\%$ in $[18,36]$ to $6.48\%$ and $6.30\%$ in
$[36,54]$. Moving an 18-unit window from $t_0=18$ to 36 in steps of
0.09 gives a maximum median of $7.15\%$ across all six quantities
and 201 windows (Fig.~\ref{fig:r1}(g--i)). Consecutive windows share
200 of 201 samples. Neither adjacent shells nor overlapping time
windows constitute independent trials.

\paragraph{Upper limit of the flux sum}
For each shell $j$ in Table~\ref{tab:r1}(b), the flux includes
transfer over \emph{all} retained shells $\ell\ge j$. Truncating this
sum at 170 on the same trajectory raises the median discrepancies
on shells 4--16 from $2.79\%$ to $4.69\%$ for the normal fluid and
from $2.98\%$ to $23.13\%$ for the superfluid. The all-mode estimates
$170\eta_n=1.804$ and $170\eta_s=0.432$ are close to the reported
$k_{\max}\eta_a$ values of 1.79 and 0.43, but the axial cutoff differs
from the largest wavevector magnitude retained by our mask. The
small value of $170\eta_s$ and the large discrepancies near shell
170 limit agreement to selected observables and bands.
\FloatBarrier

\subsection{Comparison with laboratory grid turbulence}
\label{sec:lab}

We used the 1.85~K experiment of Varga et al.~\cite{varga2018} with a
grid towing speed of 300~mm/s. We digitized the normal-fluid transverse
velocity variance $K(t)$ and second-order transverse structure function
from Figs.~3(a) and~4(a) of
\href{https://arxiv.org/abs/1806.11353v1}{arXiv:1806.11353v1}.
Assuming isotropy, we set the initial vector RMS speed of each fluid
to $\sqrt{3K(2\,{\rm s})}=12.69$~mm/s. This fixes the mean variance
over three directions. The initial $y$-variance averaged
60.98~mm$^2$/s$^2$ across the three seeds, compared with the measured
53.66~mm$^2$/s$^2$. We evolved the fields for 2~s in a periodic
9.5~mm cube using the parameters of Ref.~\cite{lvov2018}.
We matched the initial frictional loss of the three local laws
($B'=0$ for HVBK) to that of global drag ($\alpha=0.181$) for the
first seed and kept the coefficients fixed.

At 4~s the mean variances and sample standard deviations on $96^3$
were $3.049\pm0.342$ (global), $2.818\pm0.193$ (HVBK),
$2.946\pm0.172$ (linear) and $2.832\pm0.215$ (GM) in mm$^2$/s$^2$.
The means are $21.9$--$23.7\%$ of the measured 12.88~mm$^2$/s$^2$.
The spread describes the three seeds, not experimental uncertainty.

For global drag and the first seed, the variance was 2.968 on $96^3$
at $\Delta t=0.5$~ms. Halving the step gave 2.966, refining only the
grid to $128^3$ gave 2.804 ($5.54\%$ lower), and moving only the
initial spectral peak and cutoff from $(2,6)$ to $(3,9)$ gave 1.598,
all in mm$^2$/s$^2$.

For the transverse structure function of $u_{n,y}$ at 88 separations
in $x$ (0.404--2.357~mm), the ratio of the three-seed mean to the
measurement ranged from 0.515 to 1.736 at 2~s. At 4~s it was below
0.30 for every law at every separation.

Across the twelve $96^3$ baseline runs, the minimum sampled
$k_{\rm ax}\eta_n$ per run ranged from 0.407 to 0.448, where
$k_{\rm ax}=2\pi\lfloor N/3\rfloor/L$ and $\eta_n$ uses the
instantaneous $Z_n$ in Eq.~\eqref{eq:r1moment}. Limited small-scale
resolution, the initial mismatch and the absence of a grid wake
prevent us from attributing the excess decay to friction alone.

\subsection{Regression tests on Miyabi-G for version 0.1.10}
\label{sec:regression}

The decay comparisons use S4D, whereas the public PS driver runs
S4G. To check whether the choice of build affects the comparison,
we ran both builds for each law for 20 steps on a $64^3$ grid at
$\Delta t=5\times10^{-4}$. The S4D and S4G values in all 54 output columns,
including step and time, agreed at steps 0, 10 and 20 to the precision
recorded in the diagnostic files. With directional friction, staging
MPI transfers through host memory or restarting at step 10 gave
the same recorded diagnostics as the uninterrupted S4G run with
device buffers. Changing the process grid from $8\times1$ to
$4\times2$ gave a maximum absolute difference of $2.84\times10^{-14}$.

In all, three jobs tested four PS builds of the 0.1.10 candidate.
Each job used eight nodes with one GH200 and one MPI rank per node.
Four MPI probes detected no errors in ring, all-to-all or nonblocking
point-to-point exchanges between GPU buffers. The 23
solver segments included the baseline tests, R1, a periodic shear
wave and two forced flows (Table~\ref{tab:release-tests}). In R1,
restarting halfway through a 40-step run on $128^3$ reproduced all
16\,512 entries sampled from the uninterrupted trajectory.
Across the R1, shear and forced-flow tests, all 87 CSV files matched
their counterparts from 0.1.9-candidate.1 byte for byte.

We then added the manual, updated the documentation and verification
tools, and tested the final archive on the host. The solver sources
and numerical inputs are byte-identical to those tested on the GPUs.
The GPU regression covers short PS trajectories. The FD comparisons,
production runs, scaling measurements and renderings are earlier results.

\FloatBarrier
\section{Computational performance and scaling}\label{sec:perf}

\subsection{Strong scaling and resource cost at fixed resolution}

We report the original S4G timings at $2048^3$ and the S4D
measurements at $512^3$. \ref{sec:release-replay} relates the
source files of those builds to the distributed version.

On a $2048^3$ grid, storing the two velocity fields in physical space
alone requires $6\times8\times2048^3$ bytes (384~GiB). We compared
128 and 256 GPUs on Miyabi-G, with one MPI rank and one GH200 per
node. Both configurations used the same double-precision executable, the initial
fields in Eq.~\eqref{eq:paired-initial} and directional HVBK friction
with $(B,B')=(0.05,0.15)$ and no external forcing. We used the densities
and viscosities in Section~\ref{sec:decay} and $\Delta t=5\times10^{-4}$.
On a $P\times1$ process grid, only the $y\leftrightarrow x$ transpose
requires communication between ranks. We used Open MPI
4.1.7rc1 for point-to-point transfers between device buffers. A checkpoint
test with the same executable recorded CUDA runtime 12.8 and cuFFT
version code 11303.

\paragraph{Timing protocol}
For each GPU count $P$, we launched the solver three times within
one allocation, always from the same initial state. After five
warm-up steps and a diagnostic evaluation, we synchronized the GPUs,
entered an MPI barrier and reset the counters. We timed steps 6--25,
including field checks, final GPU synchronization and the closing
MPI barrier. We excluded the reduction of elapsed times, endpoint
diagnostics, spectral output and checkpoint I/O. For launch $i$,
$\tau_i=\max_r T_{ir}/20$, where $T_{ir}$ is the wall time on rank
$r$. The spread in Table~\ref{tab:timings} measures repeatability
within an allocation; it does not capture differences across allocations.

\begin{table}[htbp]
\centering
\caption{Strong scaling of the $2048^3$ directional HVBK solver on
Miyabi-G. The $\tau_i$ follow launch order. CV is the sample standard
deviation divided by the mean. The last two groups cover all 20 timed
steps. The reported FFT and transpose times are medians; the latter
include the exchange times.}
\label{tab:timings}\par\vspace{5pt}
\small
\begin{tabular*}{\linewidth}{@{\extracolsep{\fill}}lrr@{}}
\toprule
Quantity & 128 GPUs & 256 GPUs\\
\midrule
$\tau_1$ (s per update) & 1.00384 & 0.63741\\
$\tau_2$ (s per update) & 1.01176 & 0.63534\\
$\tau_3$ (s per update) & 1.00441 & 0.63577\\
Median (s per update) & 1.00441 & 0.63577\\
CV (\%) & 0.439 & 0.172\\
GPU-seconds per update & 128.56 & 162.76\\
Largest memory sample (GiB per rank) & 39.65 & 20.15\\
\midrule
Local FFTs (s) & 0.402 & 0.207\\
All transposes (s) & 18.877 & 12.086\\
Distributed exchange within transposes (s) & 16.603 & 10.225\\
\midrule
Off-rank messages per rank & 51\,816 & 104\,040\\
Payload per send (MiB) & 4.004 & 1.001\\
Total off-rank payload per rank (GiB) & 202.60 & 101.70\\
\bottomrule
\end{tabular*}
\end{table}

Doubling $P$ gave a speedup of 1.580 and a parallel efficiency of
$79.0\%$ relative to 128 GPUs. Elapsed time fell by $36.7\%$
but GPU-seconds per update rose by $26.6\%$. The largest memory sample per rank nearly halved.
We sampled total minus free device memory six times per launch
and took the maximum across samples, ranks and launches. This
quantity includes other allocations and may miss transient peaks.
At steps 5 and 25 we compared $E_n,E_s,E_\rho,Z_n,Z_s$, the frictional
loss and both component energy tendencies. Normalizing each absolute
difference between layouts by the larger magnitude of the two values
gave a maximum relative difference of $3.54\times10^{-16}$.

\paragraph{Communication cost of the transpose}
Each step transforms six rotational and three friction components
to Fourier space. The diagnostic at step 5 leaves both velocities
and curls in the real-space cache. Thus only 19 of the 20 steps
require the twelve inverse transforms, giving 180 forward and 228
inverse scalar transforms. Each distributed transpose sends one block
of $16(2048/P)^2\,1025$ bytes to each of $P-1$ other ranks. The
408 transposes therefore move about half as many bytes per rank on
256 GPUs, but in twice as many sends. These are logical payloads
excluding the self-copy, not measurements of network traffic.

Transposes sped up by a factor of 1.56, close to the overall
speedup of 1.58. The speedup for local FFTs was 1.94. The local FFT timer records the
maximum accumulated time over ranks. The transpose timer sums the
rank maxima for packing, exchange and unpacking in each direction.
The distributed exchange time includes waits and local copies in
both directions. These timings identify data redistribution as the
main target for optimization, although they do not separate bandwidth
and synchronization costs.

\subsection{Restart accuracy and cost of a complete trajectory}

The twelve complex arrays in a 256-rank checkpoint occupy
$12\times16\times2048^2\times1025$ bytes (768.75~GiB) before headers.
A separate trial took 17.70~s to save and 17.66~s to restore this
state. We compared four uninterrupted updates with two updates followed
by a restart and two further updates. All 54 diagnostic columns agreed
at steps 2 and 4. The maximum absolute difference over the normal,
superfluid, cross and relative energy spectra was $1.97\times10^{-31}$.

The six production segments ended at steps 1000, 5000, 10\,000,
10\,250, 11\,250 and 20\,000. The solver ran for 16\,700.2~s in total
(4.64~h on 256 GPUs, or 1188 GPU-hours), excluding queue time, gaps
and discarded attempts. Including startup, diagnostics, spectra and
restarts raised the mean cost per update to 0.835~s, compared with
0.636~s in the timed loop. Spectral output (908~s), six saves
(109~s) and five restores (89~s) account for only part of the difference.

Counting each shared endpoint once gave 401 samples from $t=0$
to $t=10$ at intervals of
$\Delta t_{\rm out}=0.025$. While $E_\rho$ decreased monotonically from
0.0158027 to 0.00257186, the two enstrophies initially grew. The sampled
maximum of $Z_n$ was 6.362 at $t=2.725$; that of $Z_s$ was 9.486 at
$t=3.950$. Integrating the two dissipation rates in
Eq.~\eqref{eq:energy-balance} by the trapezoidal rule gave a total loss
of 0.013230992, compared with an observed decrease of 0.013230841.
The relative residual, normalized by the larger loss, was
$1.14\times10^{-5}$. This budget check spans all five restarts for
the directional law. We compare the three closures separately on
smaller grids.

For directional HVBK we compared these 401 samples with the
$512^3$ and $1024^3$ histories of Section~\ref{sec:vv-grid}.
With the finer history as denominator, the relative RMS difference
fell from $0.00761\%$ for $512^3$ versus $1024^3$ to $0.000354\%$
for $1024^3$ versus $2048^3$ in $Z_n$. The corresponding pairs were
$0.00904\%$ and $0.000668\%$ in $Z_s$, and $0.000291\%$ and
$0.0000232\%$ in $E_\rho$. The step stayed fixed, but the rank
count increased from 8 to 64 to 256 and the last run used S4G
instead of S4D. This checks consistency across configurations,
not a spatial order of convergence.

\begin{figure}[htbp]
\centering
\includegraphics[width=\linewidth]{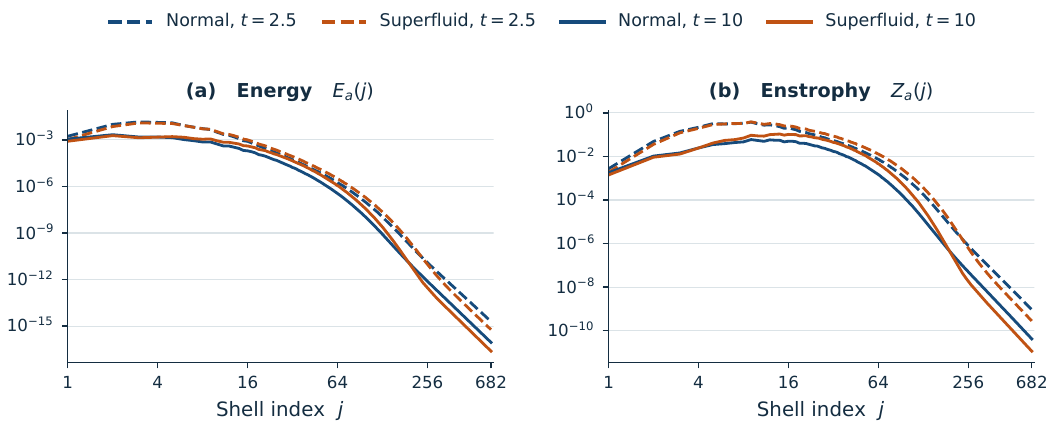}
\caption{Decay on a $2048^3$ grid with directional HVBK friction.
(a) Energy from the Fourier velocity coefficients. (b) Enstrophy
from their spectral curl. Dashed and solid lines show $t=2.5$ and
$t=10$, respectively. The shell index $j$ in
Eq.~\eqref{eq:spectra} runs from 1 to the axial cutoff of 682.
The plotted range does not establish the accuracy of each shell sum.\plotnote{Plotting code: \nolinkurl{plots.py}.}}
\label{fig:large}
\end{figure}

The spectral curl weights high wavenumbers more strongly in
enstrophy than in energy (Fig.~\ref{fig:large}). We show the spectra
without fitting a power law. The magnitude of a quadratic shell sum
does not indicate the roundoff error in a velocity coefficient.

\subsection{Eight-GPU runs on two systems}
\label{sec:portability}

\paragraph{Agreement at a fixed step size}
The $512^3$ runs in Section~\ref{sec:vv-grid} used eight GH200 GPUs
on eight Miyabi-G nodes and eight A100 GPUs on one Wisteria-A node.
The two site builds used the same S4D sources, archived in version 0.1.9.
The CUDA runtime versions were 12.8 and 12.2, respectively.
We compared the two outputs for each closure and step size, using
the Wisteria-A norm as the denominator. Over the full history the
largest relative RMS differences among the 15 diagnostics were
$8.13\times10^{-16}$ at $h$ and $9.26\times10^{-16}$ at $h/2$.
Including the shorter windows raised the maximum to
$1.52\times10^{-14}$ for $X_{\rm sym}$ on $[8,10]$. The largest
relative $\ell^2$ difference over the full shell range was
$3.02\times10^{-15}$ for the GM slip spectrum at $t=10$.
This agreement concerns the recorded observables, not pointwise
identity of the three-dimensional fields.

\paragraph{Cost of a distributed transform}
For the 20\,000-step HVBK trajectory, the solver averaged 191.86~ms
per step on Miyabi-G and 102.17~ms on Wisteria-A. We summed the
maximum rank time in each of two segments and divided by the total
number of steps. Unlike the short benchmark in
Table~\ref{tab:timings}, these times include diagnostics, spectra
and checkpoint writes, but exclude initialization and restart reads.

Local FFTs were faster on Miyabi-G (5.86 versus 17.74~ms per
step), but exchanges were slower (109.09 versus 29.21~ms per step). With an $8\times1$ layout, the
$y\leftrightarrow x$ transpose spans eight nodes on Miyabi-G but
stays within one node on Wisteria-A. The exchange counters include
synchronization and local copies. We timed one trajectory per
configuration. Because GPU type, node placement and software stack
all varied, the results neither isolate network costs nor measure
the relative performance of the GPUs alone.

\FloatBarrier
\section{Comparative study of mutual-friction closures}\label{sec:decay}

\subsection{Matched initial dissipation, unequal component powers}
\label{sec:common}

We started all three decays from the same velocity fields
[Eq.~\eqref{eq:paired-initial}], using one of
Eqs.~\eqref{eq:hvbk-force}--\eqref{eq:gm-force} in each run.
The $512^3$ runs used eight GPUs ($8\times1$); the $1024^3$ runs
used 64 GPUs ($64\times1$). Both grids used
\[
 (\rho_n,\rho_s)=(0.04594,0.09936),\quad
 (\nu_n,\nu_s)=(0.000625,0.0005625),\quad
 \Delta t=5\times10^{-4}.
\]
These parameters extend the short tests in Section~\ref{sec:vv-grid}
to $t=10$. Since $\nu_s/\nu_n=0.90$ matches the ratio of the initial
RMS speeds, the two components have the same initial Reynolds number
$U_a(0)L/\nu_a$ for any common length $L$. We do not
associate these benchmark parameters with a specific bath temperature.

Equation~\eqref{eq:calibration} gives
$\alpha_{\rm eff}=0.03323954558119941$ and $A=0.1526377669112372$.
With these coefficients fixed, the initial frictional dissipation
rates for both isotropic laws agree with HVBK to within
$8.2\times10^{-8}$ in relative terms on both grids.
Each run starts at $E_\rho(0)=0.0158027$. Through $t=10$, we recorded
401 diagnostic samples at intervals of 0.025 and 21 spectra at
intervals of 0.5. We present the $512^3$ results first, then test
the sensitivity of the differences between closures to grid spacing
and time step in Sections~\ref{sec:paired-grid} and~\ref{sec:paired-time}.

\begin{figure}[tbp]
\centering
\includegraphics[width=.99\linewidth]{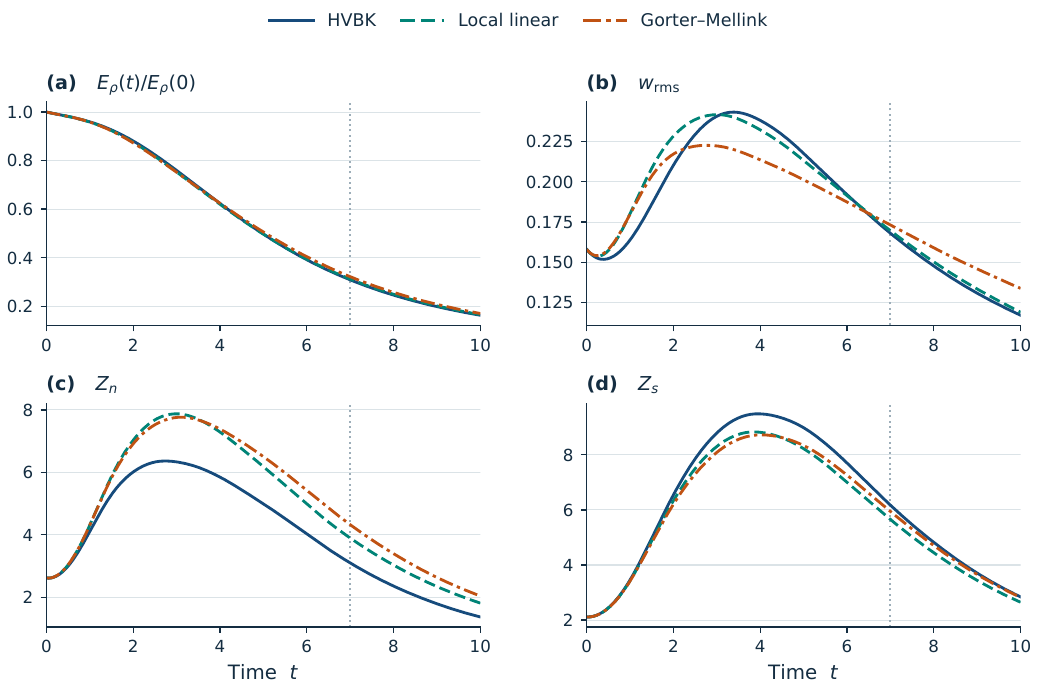}
\caption{Decay of a single initial realization under three friction
laws on the $512^3$ grid. The curves for (a) normalized mixture
energy nearly coincide. Those for (b) RMS slip speed, (c) normal-fluid
enstrophy and (d) superfluid enstrophy separate. Dotted lines mark
$t=7$, the time of the snapshots in Fig.~\ref{fig:q}.\plotnote{Plotting code: \nolinkurl{plots.py}.}}
\label{fig:history}
\end{figure}

The initial powers in Table~\ref{tab:terminal} illustrate what the
calibration leaves undetermined. At $t=0$, friction removes energy
from the normal fluid and supplies it to the superfluid in all three
runs. Yet $P_s(0)$ is $14.2\%$ smaller for GM than for HVBK. An
almost equal decrease in $|P_n(0)|$ preserves the net loss.
Even the largest $P_s(0)$ falls short of the superfluid viscous
loss of $2.364\times10^{-4}$, so both component energies initially
decrease. Although $P_s(0)>0$, the work done by friction on the
superfluid over the full decay is negative for all three laws.

The mixture energies remain close in Fig.~\ref{fig:history}(a).
In contrast, GM gives the lowest peak RMS slip speed but the
highest final value (panel b). The peaks are 0.2433 for HVBK,
0.2417 for linear drag and 0.2227 for GM. The GM curve overtakes
the HVBK curve between $t=6.425$ and 6.450. In the same order,
the peak normal-fluid enstrophies are 6.36, 7.87 and 7.76,
and the peak superfluid enstrophies are 9.49, 8.83 and 8.72
(panels c,d). Directional friction thus gives the lowest peak
in the normal fluid and the highest in the superfluid.

\FloatBarrier
\subsection{Three-dimensional structure at a common time}

\begin{figure}[tbp]
\centering
\begingroup
\newcommand{\cubeview}[2]{\includegraphics[viewport=342 112 1578 1312,clip,width=.287\linewidth]{Q-#1-#2.png}}
\newcommand{\speedview}[1]{%
\begingroup\setlength{\unitlength}{.001\linewidth}\scriptsize\sffamily
\begin{picture}(92,248)
\put(0,14){\includegraphics[viewport=1596 216 1644 1137,clip,width=.01147\linewidth]{Q-hvbk-#1.png}}
\def\speedticks##1,##2,##3,##4,##5;{%
\put(17,234){\makebox(0,0)[l]{##1}}
\put(17,179){\makebox(0,0)[l]{##2}}
\put(17,124){\makebox(0,0)[l]{##3}}
\put(17,69){\makebox(0,0)[l]{##4}}
\put(17,14){\makebox(0,0)[l]{##5}}}
\if n#1\speedticks 1.286,0.965,0.644,0.324,0.0029;\else
\speedticks 1.311,0.984,0.658,0.331,0.0049;\fi
\end{picture}\endgroup}
\newcommand{\imageband}[1]{%
\noindent\makebox[\linewidth][s]{\cubeview{hvbk}{#1}\hfill
\cubeview{linear}{#1}\hfill
\cubeview{gm}{#1}\hfill
\raisebox{.016\linewidth}{\speedview{#1}}}\par}
\small
\noindent\makebox[\linewidth][s]{\makebox[.287\linewidth]{\textbf{HVBK}}\hfill
\makebox[.287\linewidth]{\textbf{Local linear}}\hfill
\makebox[.287\linewidth]{\textbf{Gorter--Mellink}}\hfill
\makebox[.092\linewidth]{\footnotesize Speed}}\par
\vspace{4pt}\hrule\vspace{4pt}
\noindent\makebox[\linewidth][l]{\textbf{(a) Normal fluid}\qquad $Q_n=10.3818$}\par
\imageband{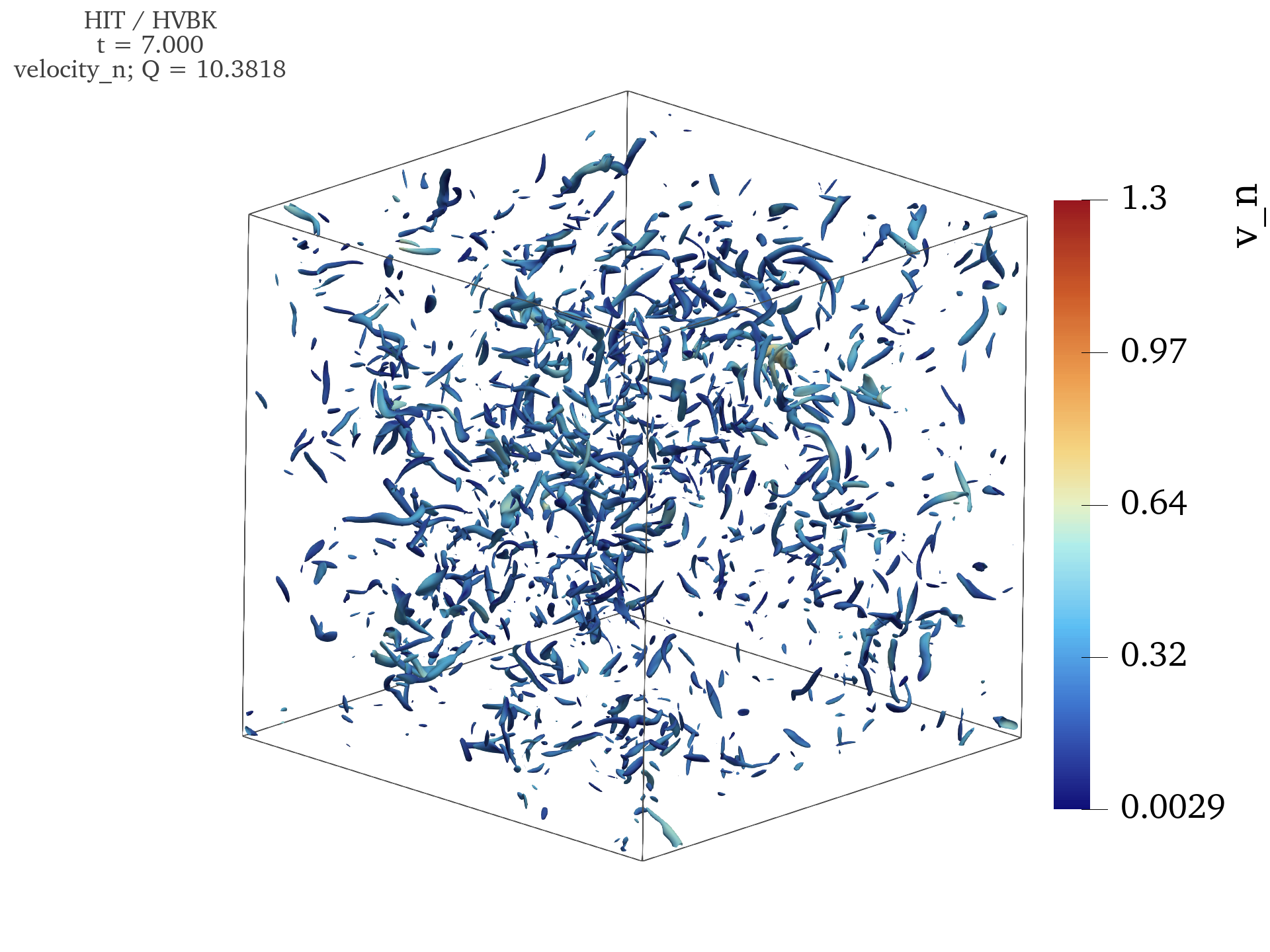}
\vspace{3pt}\hrule\vspace{4pt}
\noindent\makebox[\linewidth][l]{\textbf{(b) Superfluid}\qquad $Q_s=13.3035$}\par
\imageband{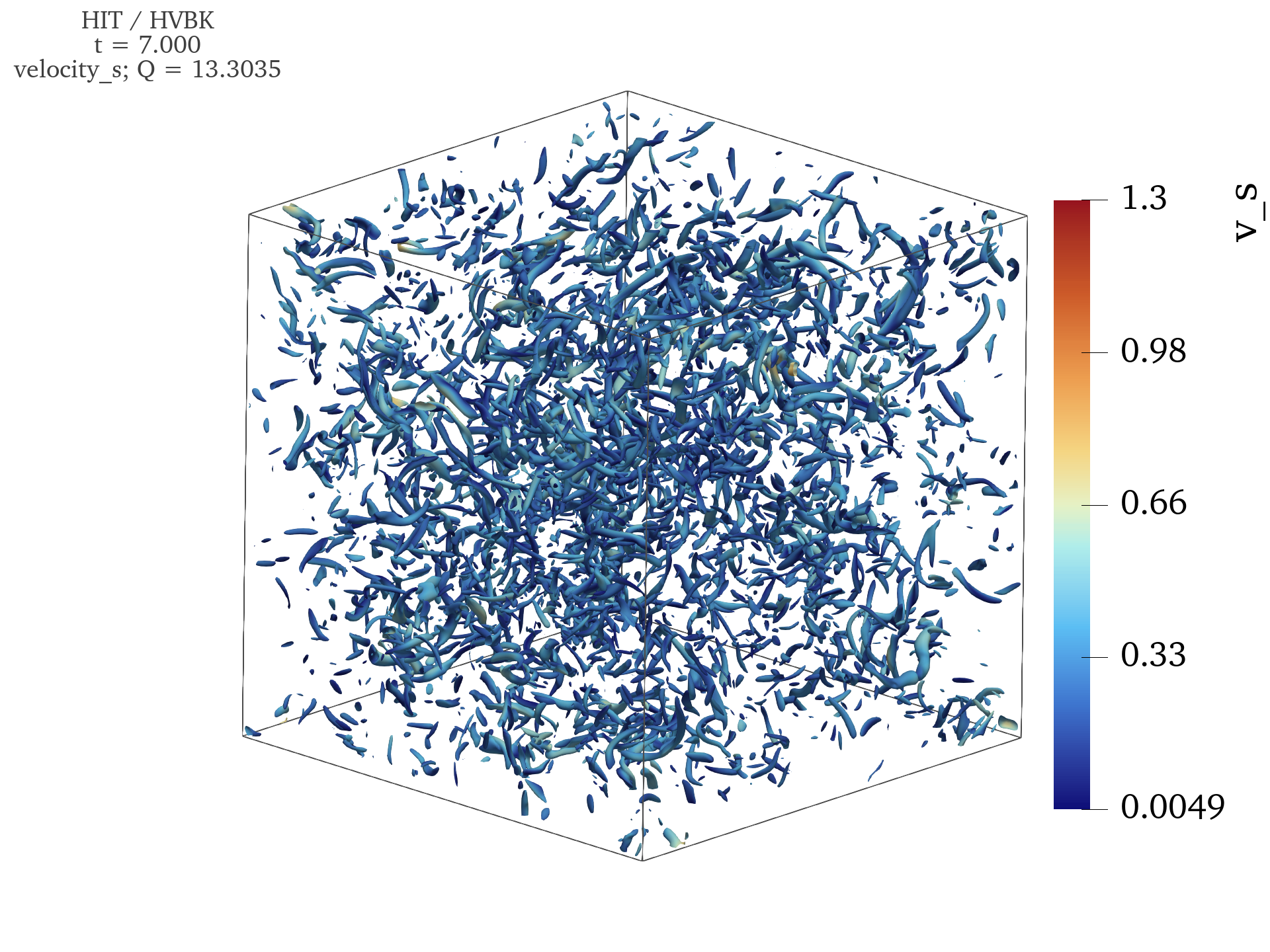}
\endgroup
\caption{Velocity-gradient structures at $t=7$ (step 14\,000)
in the $512^3$ decays. Colour denotes local speed on isosurfaces
of $Q_a$ [Eq.~\eqref{eq:qviz}] for (a) the normal fluid and (b) the
superfluid. All panels share the same viewing direction. The isovalue
and speed scale are fixed within each row but differ between rows.
The surfaces show coarse-grained motion, not individual quantized
vortex cores. Separate runs with the physical settings of
Fig.~\ref{fig:history} supplied VTK data every 200 steps for these
ParaView renderings.}
\label{fig:q}
\end{figure}

Figure~\ref{fig:q} compares positive-$Q_a$ isosurfaces at $t=7$,
after the enstrophy peaks, when elongated structures are still
visible. Relative to HVBK, linear drag and GM yield $1.01\%$ and
$4.19\%$ more mixture energy, respectively. Their normal-fluid
enstrophies are $25.72\%$ and $39.55\%$ higher, whereas their
superfluid enstrophies are $8.44\%$ and $3.70\%$ lower.

At the normal-fluid threshold, tubular structures appear to occupy
more of the central region for GM than for HVBK. The difference
is less pronounced in the superfluid. We obtained the enstrophies
from the full double-precision fields. Because $Q_a$ depends on both
strain and rotation, the projections cannot measure enstrophy.
The two rows use different thresholds. To quantify velocity alignment
between components, we therefore use the cross-spectrum rather than
the apparent overlap of isosurfaces.

\subsection{Why the mixture energies remain close}

\begin{table}[tbp]
\centering\small
\renewcommand{\arraystretch}{1.02}
\newcommand{\InitialPowerRows}{%
$10^4 D_f(0)$ & $1.5753$ & $1.5753$ & $1.5753$\\
$10^4 P_n(0)$ & $-2.4190$ & $-2.3144$ & $-2.2994$\\
$10^4 P_s(0)$ & $+0.8436$ & $+0.7391$ & $+0.7241$\\
}

\caption{Initial powers, final state and integrated energy budgets
for the three $512^3$ decays. All integrals span $0\le t\le10$.
Positive $P_a$ denotes power supplied to fluid $a$.
$D_{\nu,a}=2\rho_a\nu_a Z_a$ is a density-weighted loss rate.
Scale factors apply only to the indicated rows. Before rounding,
$P_n+P_s=-D_f$.}
\label{tab:terminal}\par\vspace{5pt}
\begin{tabular*}{\linewidth}{@{\extracolsep{\fill}}lrrr@{}}
\toprule
Quantity & HVBK & Local linear & GM\\\midrule
\InitialPowerRows
\midrule
$10^3 E_\rho(10)$ & 2.57183 & 2.60988 & 2.68664\\
$10^3 E_n(10)$ & 14.6702 & 16.8780 & 17.8683\\
$10^3 E_s(10)$ & 19.1011 & 18.4632 & 18.7779\\
$10^3 E_w(10)$ & 6.86433 & 7.09280 & 8.96301\\
$C_{ns}(10)$ & 0.80369 & 0.80011 & 0.75565\\
$Z_n(10)$ & 1.36737 & 1.81126 & 2.04025\\
$Z_s(10)$ & 2.84216 & 2.65000 & 2.82556\\
$\kappa_n(10)=\sqrt{Z_n/E_n}$ & 9.6544 & 10.3593 & 10.6856\\
\midrule
$10^3\int D_f\,dt$ & 3.94807 & 3.87705 & 3.60737\\
$10^3\int D_\nu\,dt$ & 9.28294 & 9.31581 & 9.50870\\
$10^3\int D_{\nu,n}\,dt$ & 2.32954 & 2.82359 & 2.92868\\
$10^3\int D_{\nu,s}\,dt$ & 6.95340 & 6.49222 & 6.58002\\
$10^3\int P_n\,dt$ & $-2.73928$ & $-2.14342$ & $-1.99279$\\
$10^3\int P_s\,dt$ & $-1.20879$ & $-1.73363$ & $-1.61458$\\
\bottomrule
\end{tabular*}
\end{table}

At $t=10$ the GM run has $4.46\%$ more density-weighted kinetic
energy than HVBK but $49.2\%$ more normal-fluid enstrophy
(Table~\ref{tab:terminal}). The contrast persists throughout the late
decay. Over the 81 saved times from $t=8$ to 10 the mixture energy
difference ranges from $4.46\%$ to $4.74\%$, while the normal
enstrophy difference ranges from $44.0\%$ to $49.2\%$. We first
explain the small energy difference, then examine how the normal-fluid
energy is distributed over scales.

\paragraph{The mixture and its components}
Let $\Delta$ denote GM minus HVBK and the superscript H denote HVBK.
At $t=10$, the normal fluid carries $26.21\%$ of $E_\rho^{\rm H}$. The $21.80\%$
increase in $E_n$ and $1.69\%$ decrease in $E_s$ therefore give
\begin{equation}
 \frac{\Delta E_\rho}{E_\rho^{\rm H}}
 = \frac{\rho_n\Delta E_n}{E_\rho^{\rm H}}
  +\frac{\rho_s\Delta E_s}{E_\rho^{\rm H}}
 = 0.05713-0.01249=0.04464 .
 \label{eq:component-contrast}
\end{equation}
The smaller energy share of the normal fluid limits its contribution
to the mixture contrast. The decrease in superfluid energy further
reduces that contrast.

\paragraph{Compensation between frictional and viscous losses}
Since the runs share the same initial fields and have no forcing,
Eq.~\eqref{eq:energy-balance} gives
\begin{equation}
 \Delta E_\rho(t) =
 -\int_0^t \Delta D_f\,dt'
 -\int_0^t \Delta D_\nu\,dt' .
 \label{eq:contrast-work}
\end{equation}
By $t=10$, GM has lost $3.407\times10^{-4}$ less energy to friction.
The additional viscous loss of $2.258\times10^{-4}$ offsets $66.3\%$
of this reduction (Fig.~\ref{fig:contrast}(a)). The absolute energy gap is
largest at the sampled time $t=6.6$ and then narrows, even as the
relative difference in normal-fluid enstrophy continues to grow.

The two components contribute with opposite signs. Relative to HVBK,
GM increases the normal viscous loss by $5.991\times10^{-4}$ and
reduces the superfluid viscous loss by $3.734\times10^{-4}$.
Since $D_{\nu,n}=2\rho_n\nu_n Z_n$, the excess normal-fluid
enstrophy itself raises the viscous dissipation rate, helping to keep
the two mixture energies close.

\paragraph{Why the normal-fluid energy difference changes sign}
For the normal component the corresponding budget is
\[
 \rho_n\Delta E_n(t) =
 \int_0^t\Delta P_n\,dt' - \int_0^t\Delta D_{\nu,n}\,dt' .
\]
At $t=2.5$ the first integral is positive: friction has removed
$3.939\times10^{-5}$ less energy from the normal fluid in GM.
The additional viscous loss of $6.504\times10^{-5}$ outweighs
this reduction. By $t=10$ the ordering has reversed:
the additional viscous loss offsets only $80.3\%$ of the
$7.465\times10^{-4}$ reduction in energy removed by friction
(Fig.~\ref{fig:contrast}(b)). Thus $\Delta E_n$ is negative at
the earlier time and positive at the later one. The reversal concerns
cumulative work, not instantaneous power.

Linear drag shows the same reversal. At $t=10$ its integrated
$P_n$ and $P_s$ differ from HVBK by $+5.959\times10^{-4}$ and
$-5.248\times10^{-4}$, respectively. Their sum changes by just
$0.710\times10^{-4}$, concealing a much larger redistribution of work.

We integrated the saved rates with trapezoidal weights and scaled each
absolute residual by the larger magnitude of the measured and predicted
energy changes. The maximum was $8.52\times10^{-5}$ over 27 budgets
(three closures, each component and their sum, and intervals $[0,10]$,
$[2.5,5.5]$ and $[8,10]$). Since subtracting two runs can
amplify this error, we checked Eq.~\eqref{eq:contrast-work} separately:
the integrated estimate $1.14948\times10^{-4}$ differs from the
observed $1.14804\times10^{-4}$ by $0.125\%$ of the gap. This tests
the budget accounting, not time-step convergence.

\subsection{Normal-fluid energy and its distribution over scales}
\label{sec:gradient}

A solenoidal Fourier mode contributes its energy times the squared
wavenumber to enstrophy. Define the energy-weighted RMS wavenumber by
\begin{equation}
 \kappa_n^2=\frac{Z_n}{E_n}
 =\frac{\sum_{\boldsymbol k}h_{\boldsymbol k}|\boldsymbol k|^2
                 |\widehat{\boldsymbol u}_n|^2}
        {\sum_{\boldsymbol k}h_{\boldsymbol k}
                 |\widehat{\boldsymbol u}_n|^2} .
 \label{eq:krms}
\end{equation}
The spectral form follows from incompressibility on the retained
modes. We evaluate the ratio from the volume diagnostics, including
the mean mode in $E_n$. A uniform change of velocity amplitude would
leave $\kappa_n$ unchanged. Instead it increases from 9.654 in HVBK
to 10.686 in GM at $t=10$. With superscript G for GM,
\begin{equation}
 \frac{Z_n^{\rm G}}{Z_n^{\rm H}} =
 \frac{E_n^{\rm G}}{E_n^{\rm H}}
 \frac{(\kappa_n^{\rm G})^2}{(\kappa_n^{\rm H})^2}
 \simeq 1.2180 \times 1.2250 \simeq 1.4921 .
 \label{eq:normal-contrast}
\end{equation}
The factorization is exact. The two factors show that the increase
in $E_n$ and the shift of energy towards higher wavenumbers
contribute comparably to the enstrophy excess. For linear drag the
factors are 1.1505 and 1.1514, giving $32.5\%$ more enstrophy
with only $1.48\%$ more mixture energy.

\begin{figure}[!htbp]
\centering
\includegraphics[width=\linewidth]{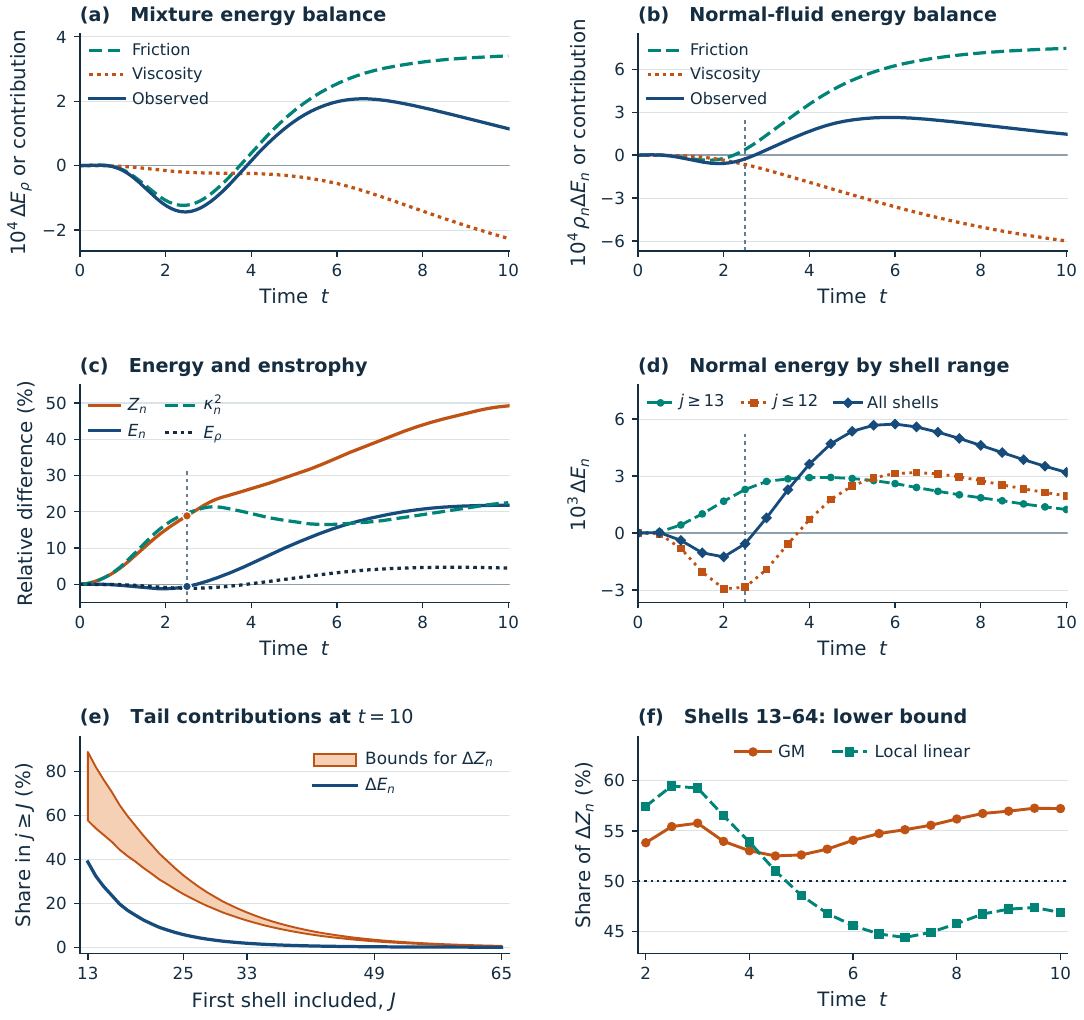}
\caption{Differences relative to HVBK at $512^3$. Panels (a--e)
compare GM with HVBK. (a,b) Cumulative contributions of friction and
viscosity to $\Delta E_\rho$ and $\rho_n\Delta E_n$, alongside the
measured differences. (c) Percentage changes in bulk quantities.
(d) Contributions to $\Delta E_n$ from shells $j\le12$ and $j\ge13$.
Vertical lines in (b--d) mark $t=2.5$.
(e) Shares of the final $\Delta E_n$ and $\Delta Z_n$ in shells
$j\ge J$. Shading shows the bounds due to finite shell width.
(f) Lower bound on the fraction of each isotropic law's excess
normal-fluid enstrophy in shells 13--64. A lower bound below
$50\%$ is inconclusive.\plotnote{Plotting code: \nolinkurl{plots.py}.}}
\label{fig:contrast}
\end{figure}

The redistribution is especially clear at $t=2.5$. The normal fluid
in GM has $0.60\%$ \emph{less} energy than in HVBK, yet
$\kappa_n^2$ is $19.59\%$ higher, giving $18.87\%$ \emph{more}
enstrophy (Fig.~\ref{fig:contrast}(c)). For linear drag the changes
in $E_n$, $\kappa_n^2$ and $Z_n$ are $-0.64\%$, $+22.12\%$ and
$+21.34\%$, respectively. A uniform rescaling of velocity cannot
produce changes of opposite sign in energy and enstrophy.

At $t=2.5$ the GM deficit in normal-fluid energy on shells $j\le12$
is $2.853\times10^{-3}$, exceeding the surplus of
$2.294\times10^{-3}$ on $j\ge13$ (Fig.~\ref{fig:contrast}(d)).
The latter shells were initially empty. Their larger weight in
$Z_n$ raises a quantitative question: how much of the enstrophy
excess lies in these shells?

\paragraph{Locating the excess without a shell-centre approximation}
The $512^3$ archive contains shell energies and total enstrophies.
It does not resolve how energy is distributed \emph{within} a shell.
In the $2\pi$ cube, $|\boldsymbol k|^2$ is an integer. For
$j\ge1$, rounding $|\boldsymbol k|$ to the nearest integer therefore
gives the bounds
\begin{equation}
 (j^2-j+1)E_n(j)\ \le\ Z_n(j)\ \le\ (j^2+j)E_n(j)
 \label{eq:shellbounds}
\end{equation}
for solenoidal fields. We sum the bounds for each run separately.
For the lower bound on the difference we subtract the HVBK upper
bound from the GM lower bound, reversing the bounds for the upper
estimate. We allow for residual divergence by subtracting at most
$\tfrac12\langle|\nabla\cdot\boldsymbol u_n|^2\rangle$ from the
lower bound for each field.

At $t=10$, shells $j\ge13$ account for $38.8\%$ of $\Delta E_n$
but between $57.6\%$ and $88.9\%$ of $\Delta Z_n$
(Fig.~\ref{fig:contrast}(e), bounds rounded outwards). The lower bound
exceeds $52.9\%$ at all 17 saved spectral times from $t=2$ to 10.

The excess is concentrated well below the grid cutoff. At $t=10$,
shells $j\ge33$ carry just $1.80\%$ of the normal-fluid energy difference
but between $12.1\%$ and $15.9\%$ of the enstrophy difference.
Shells $j\ge65$ contribute less than $0.62\%$ of $\Delta Z_n$.
Applying the two bounds directly to shells 13--64 gives
$57.2$--$88.3\%$ of the terminal $\Delta Z_n$ for GM. Even the
lower bound exceeds half at all 17 spectral outputs from
$t=2$ to 10 (Fig.~\ref{fig:contrast}(f)). These percentages refer
to the difference between flows, not the enstrophy of either flow.

For local linear drag the same band accounts for $46.9$--$90.3\%$
of the final excess. The lower bound exceeds half at six of the
17 times. At the other eleven times the bounds do not establish
whether these shells contribute more than half.

\subsection{Scale dependence of intercomponent alignment}

To quantify the role of slip, define the mass-averaged velocity
$\boldsymbol u_{\rm mom}=(\rho_n\boldsymbol u_n+\rho_s\boldsymbol u_s)/\rho$
and the reduced density $\mu=\rho_n\rho_s/\rho$. Completing the square
gives the exact decomposition
\begin{equation}
 E_\rho=\tfrac12\rho\langle|\boldsymbol u_{\rm mom}|^2\rangle
       +\mu E_w.
 \label{eq:split}
\end{equation}
For HVBK, linear drag and GM the second term accounts for $8.38\%$,
$8.54\%$ and $10.48\%$ of the final energy. Yet for GM minus HVBK
it contributes $6.59\times10^{-5}$ of the $1.148\times10^{-4}$
terminal energy difference, or $57.4\%$. The same fraction for linear
drag minus HVBK is only $18.9\%$. These fractions describe differences
between endpoint states; they are not fractions of the work done by
friction.

The slip depends on both velocity amplitudes and their correlation
[Eq.~\eqref{eq:slip}]. For a shell of index $j$ containing energy in
both fluids, define the correlation
$C_{ns}(j)=E_{ns}(j)/\sqrt{E_n(j)E_s(j)}$, with the same factor of
one half in the cross-spectrum and both auto-spectra.

\begin{figure}[tbp]
\centering
\includegraphics[width=\linewidth]{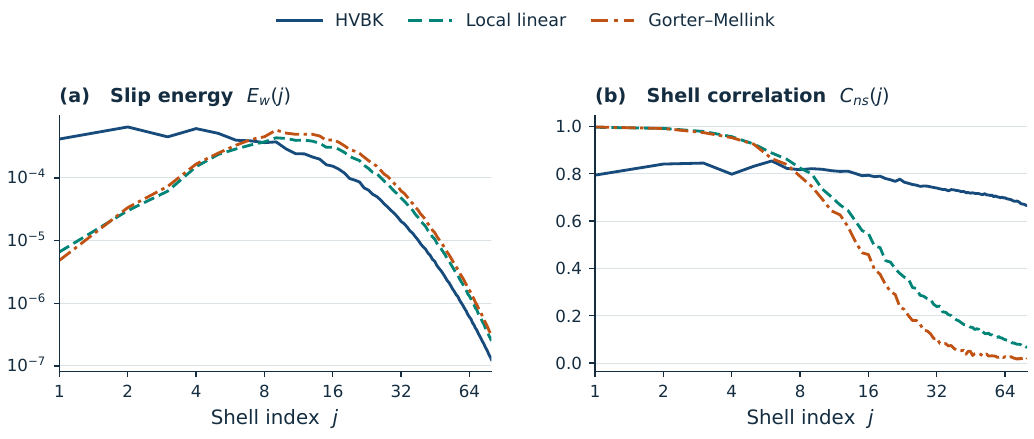}
\caption{Relative motion at $t=10$ on the $512^3$ grid.
(a) Slip energy $E_w(j)$ and (b) intercomponent velocity
correlation $C_{ns}(j)$ in each shell of the $2\pi$ cube.
We restrict the plot to $1\leq j\leq80$ to avoid interpreting
correlations in the weak spectral tail.\plotnote{Plotting code: \nolinkurl{plots.py}.}}
\label{fig:shell}
\end{figure}

At $t=10$, HVBK and linear drag yield almost identical bulk correlations
(0.804 and 0.800), but their relative ordering reverses with scale
(Fig.~\ref{fig:shell}). At $j=4$, both isotropic laws give
$C_{ns}\simeq0.95$, compared with 0.80 for HVBK. At $j=32$,
the correlations are 0.74, 0.24 and 0.11 for HVBK, linear drag and GM,
respectively. The same ordering persists at $j=64$, where the values
are 0.70, 0.10 and 0.03. In this realization, isotropic drag thus
gives stronger alignment than HVBK at large scales but much weaker
alignment at smaller scales.

\paragraph{Sensitivity of shell correlations}
Normalizing by two small shell energies could magnify discrepancies
between grids. We therefore repeated the comparison at the same
three shells on the finer grid. For each law the absolute change in
$C_{ns}$ at $j=4$, 32 and 64 is below $1.1\times10^{-4}$.
By comparison, at $j=32$ the correlation under HVBK exceeds that
under GM by about 0.63 on both grids. The difference between
HVBK and linear drag is about 0.50 at this shell, despite a
difference of only 0.004 in the bulk at $512^3$. These checks
apply to the specified shells, not the weak spectral tail.

\subsection{Sensitivity of the closure differences to grid refinement}
\label{sec:paired-grid}

To test whether the grid changes the separation between the closures,
we first compared each observable $q$ for law $c$ with directional
HVBK (H) at the same time on the same $N^3$ grid:
\[
 r_{c,N}(q,t)=100\left[\frac{q_{c,N}(t)}{q_{{\rm H},N}(t)}-1\right],
 \qquad c\in\{\text{local linear},\text{GM}\}.
\]
We then compared $r_{c,512}$ with $r_{c,1024}$ in percentage points.
The norms in Section~\ref{sec:vv-grid} compare grids for each law;
here we compare laws before comparing grids.

\begin{table}[htbp]
\centering\small
\renewcommand{\arraystretch}{1.22}
\newcommand{\PairedGridRows}{%
$E_\rho$ & $+1.4794$ & $+1.4798$ & $+4.4639$ & $+4.4629$ & 0.00104 \\
$E_n$ & $+15.0496$ & $+15.0477$ & $+21.7997$ & $+21.7955$ & 0.00488 \\
$E_s$ & $-3.3394$ & $-3.3385$ & $-1.6921$ & $-1.6923$ & 0.00204 \\
$\kappa_n^2$ & $+15.1355$ & $+15.1350$ & $+22.5039$ & $+22.4996$ & 0.00896 \\
$Z_n$ & $+32.4630$ & $+32.4602$ & $+49.2093$ & $+49.1990$ & 0.01562 \\
$Z_s$ & $-6.7613$ & $-6.7578$ & $-0.5842$ & $-0.5817$ & 0.01072 \\
}

\caption{Closure differences $r_{c,N}$ at $t=10$ (percent),
relative to HVBK on the same grid. The last column gives the maximum
absolute change in $r_{c,N}$ upon refinement, over both isotropic
laws and all 401 times, in percentage points (pp). Extra digits
resolve changes between grids without implying continuum accuracy.}
\label{tab:paired-grid}\par\vspace{5pt}
\begin{tabular*}{\linewidth}{@{\extracolsep{\fill}}lrrrrr@{}}
\toprule
&\multicolumn{2}{c}{Local linear}&\multicolumn{2}{c}{GM}&
Max.\ change (pp)\\
\cmidrule(lr){2-3}\cmidrule(lr){4-5}
Observable & $512^3$ & $1024^3$ & $512^3$ & $1024^3$ & $0\le t\le10$\\
\midrule
\PairedGridRows
\bottomrule
\end{tabular*}
\end{table}

\FloatBarrier
\paragraph{Magnitude of the differences}
Using the unrounded values behind Table~\ref{tab:paired-grid},
we find that grid refinement changes the GM excess at $t=10$
by 0.0010 percentage points in mixture energy and 0.0104 points
in normal-fluid enstrophy. Over the full
record the largest changes are below 0.0011 and 0.016 points,
respectively. Both isotropic laws
leave the normal fluid with more energy and the superfluid with less
at the end of the decay. In the GM runs, the fraction of the
reduction in frictional loss offset by additional viscous dissipation
is $66.26\%$ at $512^3$ and $66.30\%$ at $1024^3$.

\paragraph{Opposite signs during the decay}
The contrast at $t=2.5$ is not confined to one output. At all 86
consecutive samples from $t=0.575$ to $2.700$, both isotropic laws
give lower $E_n$ but higher $Z_n$ than HVBK on both grids.
In this interval the increase in $\kappa_n^2$ must more than compensate
for the decrease in $E_n$. At $t=2.5$, for example, the GM differences
in $(E_n,Z_n)$ are $(-0.602\%,+18.872\%)$ at $512^3$ and
$(-0.603\%,+18.869\%)$ at $1024^3$.

The ordering of the two integrals in the normal-fluid budget at
$t=2.5$ and 10 also persists for both isotropic laws on both grids
and in every time-step test (Section~\ref{sec:paired-time}). Relative to the measured
$|\rho_n\Delta E_n|$ for each comparison, the largest residuals
at these times were $0.086\%$ and $0.390\%$, respectively.

\paragraph{Contribution from a fixed range of scales}
Although the axial cutoff increases from 170 to 341,
we compare the same shells on both grids. Applying
Eq.~\eqref{eq:shellbounds} directly
to shells 13--64 avoids bounding the same tail twice. On both grids
these shells account for at least $57.2\%$ of the GM normal-fluid enstrophy
excess at $t=10$ and more than $52.5\%$ at each of the 17 spectral
outputs from $t=2$ to 10. For linear drag the terminal bounds still
straddle $50\%$ on both grids (approximately $47$--$90\%$).
The bounds thus establish a majority contribution for GM, but
leave that question open for linear drag. They do not test
agreement across the full dissipative range.

\subsection{Sensitivity of the closure differences to the time step}
\label{sec:paired-time}

\begin{figure}[htbp]
\centering
\includegraphics[width=\linewidth]{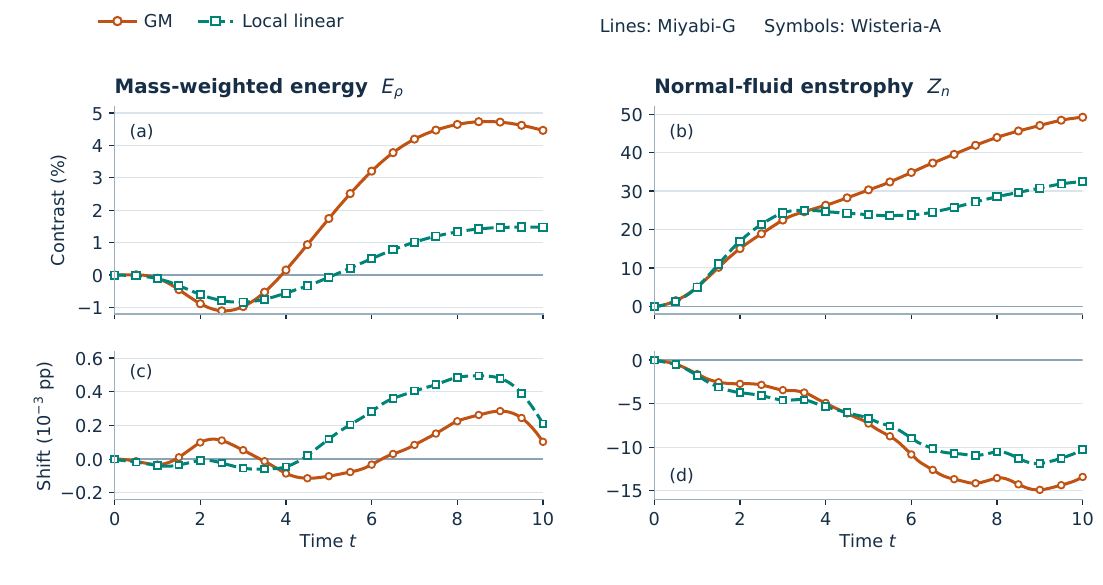}
\caption{Time-step sensitivity at $512^3$.
(a,b) Differences in mixture energy and normal-fluid enstrophy
relative to HVBK at $\Delta t=2.5\times10^{-4}$.
(c,d) Changes in these differences upon halving $\Delta t$ from
$5\times10^{-4}$, in units of $0.001$ percentage points.
Lines show all 401 Miyabi-G samples. Symbols show Wisteria-A
samples at intervals of 0.5. The two columns use different scales.\plotnote{Plotting code: \nolinkurl{timestep/plot_sensitivity.py}.}}
\label{fig:paired-time}
\end{figure}

At $512^3$ we compared each isotropic law with HVBK at the
\emph{same} step size, either $h=5\times10^{-4}$ or $h/2$.
Figure~\ref{fig:paired-time} shows the contrast at $h/2$ and the
change $r_{c,512}^{h/2}-r_{c,512}^{h}$ in percentage points.
The change is small even late in the decay, when normal-fluid
enstrophy separates most strongly.

At $t=10$ the GM excess changed from $4.4639\%$ to $4.4640\%$
in $E_\rho$ and from $49.2093\%$ to $49.1959\%$ in $Z_n$.
For linear drag the corresponding changes were from $1.4794\%$ to
$1.4796\%$ and from $32.4630\%$ to $32.4527\%$. Across both
isotropic laws and all output times, the largest absolute shifts
in $E_\rho$ and $Z_n$ were 0.00050 and 0.0149 percentage points,
respectively. Of the six observables in Table~\ref{tab:paired-grid},
$E_n$ showed the largest shift: the GM contrast at $t=10$ fell
from $21.7997\%$ to $21.7703\%$.

Both isotropic laws gave lower $E_n$ and higher $Z_n$ than HVBK
at the same 86 consecutive times on each system at either step size.
For GM, the minimum lower bound on the contribution of shells 13--64
over the 17 spectra from $t=2$ to 10 rose from $52.52\%$ to
$52.53\%$. For linear drag the bound exceeded half at only six
times, leaving the other eleven unresolved. The fraction of the
reduction in frictional loss offset by viscous dissipation changed
from $66.26\%$ to $66.28\%$ for GM and from $46.27\%$ to $46.33\%$
for linear drag.

We also checked the energy balances of each component and the
mixture over all three windows. On both machines the largest
relative residual fell from $0.00852\%$ at $h$ to $0.00456\%$ at
$h/2$. Both maxima occurred for the normal fluid under HVBK on
$[8,10]$. The power integrals use the same output spacing of
0.025, so the residual includes quadrature error.

\paragraph{Oblique modes above shell 170}
The rectangular mask retains oblique modes beyond shell 170.
For each spectrum, Eq.~\eqref{eq:shellbounds} bounds the
fraction of $Z_a$ above shell 170 by
$\sum_{j\ge171} j(j+1) E_a(j)/Z_a$.
Across all 252 spectra (two systems, two steps, three laws and 21
times), the bound stayed below $0.014\%$ for the normal fluid and
$0.019\%$ for the superfluid. In contrast, the forced R1 run gave
$22.1\%$ for the superfluid as a ratio of time averages
(Section~\ref{sec:r1}). Both tests concern retained modes only;
neither bounds aliasing or contributions from unresolved scales.

\FloatBarrier
\section{Discussion}\label{sec:discussion}

\subsection{Component work and vorticity at matched initial dissipation}

Roche et al.~\cite{roche2009} examined the work of mutual friction
on each component in forced turbulence. In our decays the mixture
energy alone obscures two effects of the closure.

\paragraph{Exchange between components}
A term in the power supplied to each fluid cancels in the mixture.
With mass fractions $f_a=\rho_a/\rho$ and the mass-averaged velocity in
Eq.~\eqref{eq:split}, we obtain
\begin{equation}
 X=\langle\boldsymbol u_{\rm mom}\cdot\boldsymbol Q\rangle,\qquad
 P_n=X-f_s D_f,\qquad
 P_s=-X-f_n D_f.
 \label{eq:paired-work}
\end{equation}
This identity follows by writing $\boldsymbol u_n=\boldsymbol u_{\rm mom}+
f_s\boldsymbol w$ and $\boldsymbol u_s=\boldsymbol u_{\rm mom}-f_n\boldsymbol w$.
The recorded exchange is $X_{\rm sym}=-X+(f_s-f_n)D_f/2$.

Matching $D_f(0)$ does not fix $X(0)$. Replacing
HVBK by GM increases $P_n(0)$ by $1.196\times10^{-5}$ and decreases
$P_s(0)$ by nearly the same amount (Table~\ref{tab:terminal}).
Integrating $P_n$ over $0\le t\le10$, we find that $X$ and
$-f_s D_f$ contribute $5.135\times10^{-4}$ and
$2.330\times10^{-4}$, respectively, to the difference in work
on the normal fluid between GM and HVBK.
Thus $X$ accounts for $68.8\%$ of that difference. For linear drag
the contributions are $5.473\times10^{-4}$ and $0.486\times10^{-4}$,
so $X$ accounts for $91.8\%$ of the difference.

The reactive $B'$ term can contribute to $X$ without dissipating
mixture energy. The closures differ in both tensor structure and
dependence on slip amplitude. Our comparison therefore cannot
isolate the effects of $B'$ or of directionality alone.

\paragraph{Effect on normal-fluid enstrophy}
Matching the loss also leaves the curl of the force undetermined.
For unforced periodic flow, we take the curl of Eq.~\eqref{eq:momentum}
for $a=n$. Taking the scalar product of the resulting equation with
$\boldsymbol\omega_n$ and averaging over the periodic box gives
\begin{equation}
 \frac{dZ_n}{dt}=
 \langle\boldsymbol\omega_n\cdot\boldsymbol S_n\boldsymbol\omega_n\rangle
 -\nu_n\langle|\nabla\boldsymbol\omega_n|^2\rangle
 +\frac{1}{\rho_n}\langle\boldsymbol\omega_n\cdot
                 (\nabla\times\boldsymbol Q)\rangle ,
 \label{eq:enstrophy-budget}
\end{equation}
where $\boldsymbol S_n$ is the strain tensor in Eq.~\eqref{eq:qviz}.
For an isotropic law $\boldsymbol Q=-\gamma\boldsymbol w$,
the curl contains both $-\gamma(\boldsymbol\omega_n-\boldsymbol\omega_s)$
and $-\nabla\gamma\times\boldsymbol w$. The latter term depends
on gradients of the superfluid vorticity magnitude for linear drag
and of the squared slip speed for GM, up to regularization.
Directional friction also depends on the local vorticity direction.
A nonnegative loss of mixture energy fixes neither the sign nor
the magnitude of the last term in Eq.~\eqref{eq:enstrophy-budget}.

Directional friction leaves slip parallel to the local superfluid
vorticity undamped, yet yields the highest velocity correlation
at $j=32$ (Fig.~\ref{fig:shell}). The force couples Fourier modes
and modifies the subsequent velocity and vorticity fields.
The bounds in Fig.~\ref{fig:contrast} and the fixed-band test in
Section~\ref{sec:paired-grid} locate much of the GM enstrophy excess
in initially empty shells. They do not measure a spectral flux or
identify which term generates the excess. Distinguishing the direct
contribution of friction from changes in vortex stretching or
diffusion would require recording the three terms in
Eq.~\eqref{eq:enstrophy-budget} separately.
A controlled follow-up could also set $B'=0$ at fixed $B$ without
changing the matched initial loss.

\subsection{A separate test with spatially uniform drag}\label{sec:muller}

To test how viscosity affects spectra under sustained forcing,
we used the \texttt{muller} driver with spatially uniform drag.
Run~I at 1.3~K in M\"uller et al.~\cite{muller2022} provides
a reference for spectral shape.
We used Eq.~\eqref{eq:global-drag}, $\alpha=0.034$,
$(\rho_n/\rho,\rho_s/\rho)=(0.048,0.952)$ and a $1024^3$ grid on
16 GPUs with $\Delta t=1.25\times10^{-4}$. Two independent Gaussian
acceleration fields, supported on $1\leq|\boldsymbol k|\leq2$, were
held fixed in time (seed 20261019). Their vector RMS values were
0.08 for the normal fluid and 0.06 for the superfluid.
Both runs started from Eq.~\eqref{eq:paired-initial}.
The reference case (\texttt{nu1x}) used $(\nu_n,\nu_s)=(10^{-3},4.3\times10^{-5})$ and reached
$t=60$. The second case (\texttt{nu2x}) doubled both diffusivities and reached $t=35$.
Both runs used the same forcing fields, but the power input
depended on the evolving velocities.

We averaged both runs over $20\leq t\leq35$ using 31 stored spectra
with trapezoidal weights. Denoting this average by an overbar,
we define
\begin{align}
 E_{\rm mom}(j)&=f_n^2 E_n(j)+f_s^2 E_s(j)+2f_nf_s E_{ns}(j),\\
 F(j)&=(j/5)^{5/3}\frac{\overline E_{\rm mom}(j)}{\overline E_{\rm mom}(5)},\qquad
 K(j)=\frac{2\overline{E_{ns}}(j)}{\overline{E_n}(j)+\overline{E_s}(j)}.
 \label{eq:muller-spectra}
\end{align}
Here $E_{\rm mom}$ is the spectrum of the mass-averaged velocity in
Eq.~\eqref{eq:split}. It excludes the slip contribution to mixture
energy per unit mass. A $k^{-5/3}$ spectrum gives a flat $F$.
Equivalently, $1-K(j)=\overline E_w(j)/[\overline E_n(j)+\overline E_s(j)]$
where the denominator is positive. Thus $K$ responds to amplitude
differences even for perfectly aligned velocity fields.

\begin{figure}[tbp]
\centering
\includegraphics[width=\linewidth]{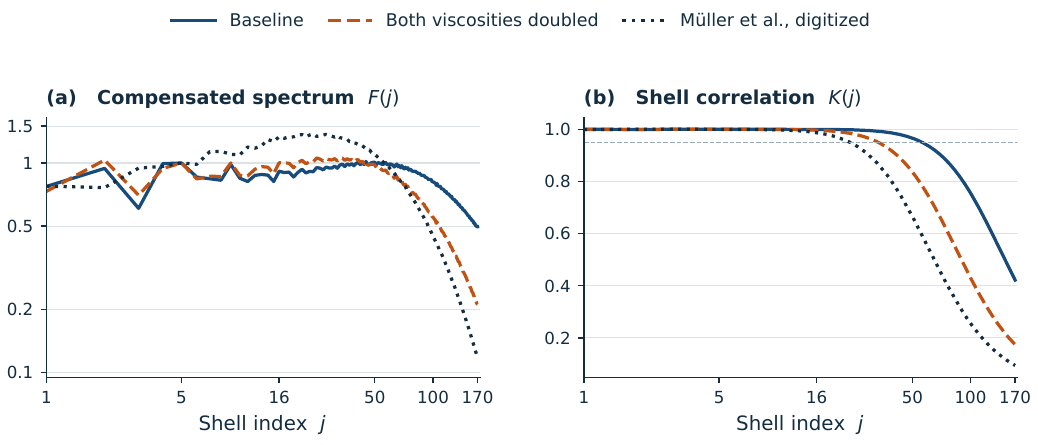}
\caption{Effect of doubling both diffusivities under spatially
uniform drag. (a) Compensated spectrum of the mass-averaged
velocity, normalized separately for each curve at shell 5.
(b) Shell correlation $K$, with the dashed line at $K=0.95$.
Our curves use $20\leq t\leq35$. The reference curves were digitized
from Fig.~5 of M\"uller et al.~\cite{muller2022} (arXiv:2204.12999v1).\plotnote{Plotting code: \nolinkurl{plots.py}.}}
\label{fig:forcing}
\end{figure}

All three curves in Fig.~\ref{fig:forcing}(b) show strong correlation
at large scales and weaker correlation at smaller scales. Starting at
$j=4$, the first shell at which $K\leq0.95$ moves from 57 to 34
when both diffusivities are doubled, compared with approximately 24
in the reference. A log--log fit of $\overline{E_{\rm mom}}$ with equal
weights on shells 5--20 gives slopes of $-1.685$ and $-1.594$,
respectively, versus approximately $-1.435$ on the digitized curve.
Thus doubling the diffusivities moves the fitted slope towards
the reference value but away from $-5/3$.

Both runs close the mixture energy budget over $20\leq t\leq35$
to within $0.006\%$ of the integrated input. In the baseline
run, however, the sum of $E_{\rm mom}(j)$
over shells 1--4 rose by $21.1\%$ from $t=47$ to 57, then fell by
$4.0\%$ from $t=57$ to 60. This record does not establish statistical
stationarity. The forcing statistics and integration scheme also
differ from those in Ref.~\cite{muller2022}. We thus recover the
decrease in correlation with increasing wavenumber, but do not
claim to reproduce stationary statistics or the reported
intermittency of circulation.

\subsection{Scope of the comparison}

In a decay study, an independent sample consists of one initial
velocity pair evolved under all three closures. Successive snapshots
of the same decay cannot replace an ensemble. Consecutive samples
from a forced flow can likewise remain correlated over long
intervals~\cite{oliver2014,rezaeiravesh2025}.
In particular, agreement across two machines provides a check on
the implementation, not a second realization of the flow.

Grid and time-step refinement affect the observables differently.
For $Z_n$, the maximum changes in the closure contrast are comparable:
0.01562 percentage points on changing the grid and rank count, and
0.01489 points on halving the time step at $512^3$. For $E_n$,
halving the time step has the larger effect (0.02939 versus
0.00488 points). Grid refinement alone would miss this sensitivity. Neither change
is a continuum error bound. Two step sizes do not determine a temporal
order, and the finer step was not tested at $1024^3$.

Repeating the paired comparison for independent initial fields would
determine how much the observed differences depend on the initial
realization. A counterflow or wall-bounded experiment would additionally
require different boundary or driving
conditions~\cite{biferale2019,polanco2020}.

\FloatBarrier
\clearpage
\section{Conclusions}\label{sec:conclusions}
The decay of mixture energy alone cannot tell us how much work
mutual friction does on each fluid. Our multi-GPU solver
compares three local friction laws at the same initial dissipation
rate and nonzero slip. Even at $t=0$, cubic GM friction supplies
the superfluid with $14.2\%$ less power than directional HVBK friction.

At $t=10$ on both $512^3$ and $1024^3$ grids, GM leaves $4.46\%$
more mixture energy but $49.2\%$ more normal-fluid enstrophy than
HVBK. For local linear drag the differences are $1.48\%$ and $32.5\%$.
In GM, increased viscous dissipation offsets two thirds of the reduction in
frictional loss. The enstrophy ratio combines two effects: the normal
fluid retains $21.8\%$ more energy and its energy-weighted mean
squared wavenumber is $22.5\%$ higher.

The shift towards smaller scales is especially clear at $t=2.5$.
Both isotropic laws give \emph{less} normal-fluid energy but
\emph{more} normal-fluid enstrophy than HVBK. On both grids, initially
unoccupied shells 13--64 account for over half the GM enstrophy
excess at all 17 spectral outputs from $t=2$ to 10. For linear drag
the lower bound exceeds half the excess at only six outputs.

Grid refinement changes the normal-fluid enstrophy contrasts by
less than 0.016 percentage points across all saved times. Halving
the time step at $512^3$ changes them by less than 0.015 percentage
points on either system. These checks establish the sensitivity of
the contrasts for one initial realization, not a ranking of the
closures for a given experiment.

In the forced benchmark R1, all six median absolute relative
differences from the digitized curves are below $6\%$ on shells
4--16 over $[18,54]$. On shells 17--32 the flux medians remain
below $3.4\%$, but the friction work magnitudes exceed the reference
by a median of $25$--$27\%$. In the laboratory comparison, setting
the initial speed from the measured variance at 2~s yielded only
$21.9$--$23.7\%$ of the measured variance at 4~s.

At $2048^3$ on Miyabi-G, doubling the GPU count from 128 to 256 reduced the
time per HVBK update by $36.7\%$ but raised the GPU cost per update
by $26.6\%$. The short regression tests connect the two baseline
solver builds used in these studies. For each friction law, S4D and S4G agreed on
all recorded diagnostic values at steps 0, 10 and 20 on $64^3$.
The companion data let readers check these tests, trace the enstrophy
difference to specific Fourier shells and evaluate the work on each
fluid without repeating the GPU calculations.

\clearpage
\appendix
\setcounter{table}{0}
\renewcommand*{\theHtable}{A.\arabic{table}}
\section{Reproducing the figures and numerical comparisons}
\label{sec:recipe}

\subsection{Reanalysis without a GPU}

The numerical companion is \nolinkurl{HVBK-CPC-CPiP-v1.12-analysis-rev4.zip}.
It includes the production observables and the short-run outputs used
in Section~\ref{sec:regression}.
Extract the companion into an empty directory. From the directory
containing \nolinkurl{reproduce.py}, run
\begin{verbatim}
python3 reproduce.py --output ../hvbk-replay
\end{verbatim}
For this analysis we recommend Python~3.12 or 3.13 with NumPy and
Matplotlib. We used Python~3.12.16, NumPy~2.3.5 and Matplotlib~3.10.8. For numerical checks with NumPy
alone, add \verb|--no-plot|. Each run needs a new output directory
outside all input trees. Neither the solver nor a GPU is required.

The script calls \nolinkurl{miyabi_checks.py} as part of each replay.
It verifies the input manifests, works on a temporary copy
and compares 6\,188 rows in 17 regenerated CSV files with the archived
summaries. Labels and row order must agree. For a stored value $x$ and
a recomputed value $y$, the test requires
$|y-x|\leq10^{-12}+10^{-11}|x|$. This tolerance applies to repeated
reductions of the same data, not to new simulations.
On success, \nolinkurl{summary.json} records \texttt{PASS}.
The output includes \nolinkurl{logs/check.txt},
\nolinkurl{logs/miyabi_checks.txt} and \nolinkurl{timestep/summary.txt}. Unless plotting is disabled,
\nolinkurl{figures/} contains seven PDFs
(Figs.~\ref{fig:r1}--\ref{fig:history} and
\ref{fig:contrast}--\ref{fig:forcing}). The script checks that the
PDFs were generated. Their appearance can vary with the plotting environment.

\paragraph{Cross-checking the software and manuscript}
Extract the software and article sources into separate directories.
Set \texttt{S} and \texttt{M} to the absolute paths containing
\nolinkurl{hvbk.sh} and \nolinkurl{main.tex}, respectively.
From the companion directory, run
\begin{verbatim}
S=/path/to/hvbk_v0_1_10
M=/path/to/paper
python3 reproduce.py --source "$S" --manuscript "$M" \
    --output ../hvbk-full
\end{verbatim}
With \verb|--source|, the script verifies the final release, compares
4\,418 rows in seven benchmark files, checks the decay data and
rendering modules, and relates the original builds to the current
sources (\ref{sec:release-replay}).
With \verb|--manuscript|, it compares the regenerated \LaTeX{} rows
for Tables~\ref{tab:r1}, \ref{tab:terminal} (initial values) and
\ref{tab:paired-grid} byte for byte and verifies the six original
images in Fig.~\ref{fig:q}. Neither option launches a simulation.
Table~\ref{tab:recipe} lists the relevant scripts and input records.

\paragraph{Checking the principal result}
Open \nolinkurl{grid/terminal.csv} in the output directory and select
\texttt{model=gm}. For $512^3$, \nolinkurl{Erho_pct} and
\nolinkurl{Zn_pct} give 4.4639 and 49.2093. For $1024^3$ they give
4.4629 and 49.1990. Both rows compare GM with HVBK at $t=10$ on
the same grid. To check the origin of the enstrophy difference,
use the two columns \nolinkurl{En_pct} and \nolinkurl{K2_pct}.
Convert each percentage $p$ to a ratio $1+p/100$ and multiply the
ratios. On the $512^3$ grid this gives
\[
 (1+0.217997)(1+0.225039)\simeq1.49209.
\]
This calculation uses the normal-fluid energy, not the mixture energy.
For the earlier sign difference at $t=2.5$, use
\nolinkurl{En_at_2p5_pct} and \nolinkurl{Zn_at_2p5_pct}.

\begin{table}[htbp]
\centering\small
\caption{How to trace each result to the numerical companion or the
article sources. The last column identifies the route for a fresh
calculation. A dash indicates that no simulation is involved.}
\label{tab:recipe}\par\vspace{5pt}
\setlength{\tabcolsep}{4pt}
\renewcommand{\arraystretch}{1.16}
\begin{tabularx}{\linewidth}{@{}>{\raggedright\arraybackslash}p{.225\linewidth}
>{\raggedright\arraybackslash}X>{\raggedright\arraybackslash}p{.18\linewidth}@{}}
\toprule
Result & Saved data and analysis & New calculation\\
\midrule
Table~\ref{tab:landscape}, Fig.~\ref{fig:pencils} &
Cited studies and repositories. \nolinkurl{pencils.tex} includes \nolinkurl{fft_pencils.pdf}. & ---\\[3pt]
Section~\ref{sec:vv-grid}, Table~\ref{tab:vvhit} &
\nolinkurl{vv_supplement.py}: operator errors and Taylor--Green velocity differences.
\nolinkurl{table2.py}: component errors and convergence rates. &
FD-A, FD-B;\newline \texttt{periodic}\\[3pt]
Table~\ref{tab:r1}, Fig.~\ref{fig:r1} &
\nolinkurl{r1_comparison.py}: spectral moments, relative differences by shell, band medians and time windows. & \texttt{verma}\\[3pt]
Section~\ref{sec:lab} &
\nolinkurl{decay_checks.py} and \nolinkurl{vv_supplement.py}: transverse variances and structure functions for three seeds. & \texttt{periodic}\\[3pt]
Section~\ref{sec:regression}, Table~\ref{tab:release-tests} &
\nolinkurl{miyabi_checks.py} reads \nolinkurl{data/miyabi/} to repeat the short-run comparisons. & See \ref{sec:release-replay}\\[3pt]
Table~\ref{tab:timings}, Fig.~\ref{fig:large} &
\nolinkurl{performance.py}: verify timings, restart records and energy balance. \nolinkurl{plots.py}: plot saved spectra. & \texttt{ps}, $2048^3$\\[3pt]
Table~\ref{tab:terminal}, Figs.~\ref{fig:history}, \ref{fig:shell} &
\nolinkurl{check.py}: integrate component budgets and sum the shell spectra for each law. & \texttt{ps}, $512^3$\\[3pt]
Fig.~\ref{fig:q} &
\nolinkurl{panels.json}: image and rendering code checksums. The manuscript supplies the six PNGs. & Separate VTK run\\[3pt]
Fig.~\ref{fig:contrast} &
\nolinkurl{contrast.py} and \nolinkurl{matched_decay.py}: integrate work and bound enstrophy contributions using 63 spectra. & \texttt{ps}, $512^3$\\[3pt]
Table~\ref{tab:paired-grid}, Sec.~\ref{sec:vv-grid} &
\nolinkurl{grid/check_grid.py}: compare six histories and 126 sets of shell sums at common times. & \texttt{ps}, $512^3$, $1024^3$\\[3pt]
Fig.~\ref{fig:paired-time}, Sec.~\ref{sec:portability} &
\nolinkurl{timestep/check_timestep.py}: compare step sizes within each system and systems at fixed step. & S4D, $512^3$\\[3pt]
Section~\ref{sec:muller}, Fig.~\ref{fig:forcing} &
\nolinkurl{uniform_check.py}: reconstruct the low modes and the comparison of viscosities. \nolinkurl{plots.py}: plot the spectra. &
\texttt{muller}\\
\bottomrule
\end{tabularx}
\end{table}

\FloatBarrier
\subsection{Checking the distributed software against the runs}
\label{sec:release-replay}

\paragraph{Identify the release}
The directory \nolinkurl{docs/manual/} contains
\nolinkurl{HVBK_Technical_Manual_v1.0.pdf} and the commands by page in
\nolinkurl{commands.md}. From the software root, run
\begin{verbatim}
bash hvbk.sh publication-status
bash hvbk.sh evidence
\end{verbatim}
The first command identifies the distribution. The second reads
\nolinkurl{provenance/MIYABI_G_V0110.json}, the application results
summarized in Chapter~10 of the manual. The GPU candidate and final archive share the same version number.
Their SHA-256 digests begin with \texttt{521449fd265c} and
\texttt{60319f83ce5a}, respectively. The companion's \nolinkurl{README.md}
gives the full checksum of the final archive.
The file \nolinkurl{provenance/RELEASE_CONTENTS.json} lists the source
identifiers and changes made during packaging. For tests on a new
installation, follow \nolinkurl{docs/qualification_runbook.md}.

\paragraph{Recompute the short-run comparisons}
From the companion directory, run
\begin{verbatim}
python3 miyabi_checks.py --source "$S"
\end{verbatim}
The script reads 183 CSV files and compares the recomputed quantities
with the release record. It checks 87 files against the earlier digests
(70 R1, three shear and 14 forced-flow files). The 96 baseline PS files
have no counterparts in the earlier test. We assessed the applications
from their logs and outputs. Final scheduler exit codes were unavailable.

\begin{table}[htbp]
\centering\small
\caption{Short PS tests on Miyabi-G. The 23 segments include control
runs and restarts. Each used eight GPUs. The last two studies shared
one job and one solver build.}\label{tab:release-tests}\par\vspace{5pt}
\setlength{\tabcolsep}{4pt}
\renewcommand{\arraystretch}{1.10}
\begin{tabularx}{\linewidth}{@{}>{\raggedright\arraybackslash}p{.20\linewidth}
>{\raggedright\arraybackslash}p{.33\linewidth}>{\raggedright\arraybackslash}X@{}}
\toprule
Study & Test & Observed result\\
\midrule
Baseline PS\newline 12 segments &
$64^3$, S4D and S4G, three laws. Check spectral sums against volume diagnostics. &
All 200 checks across 25 outputs passed. Maximum absolute differences were
$2.78\times10^{-17}$ for $E_a$ and $1.33\times10^{-15}$ for $Z_a$.\\ \addlinespace[4pt]
R1\newline 6 segments &
$64^3$, 40, 80 and 160 steps to $t=0.036$. At $128^3$, compare 40 steps
with two runs of 20. &
Relative differences fell from $1.5804\times10^{-5}$ to
$8.0369\times10^{-6}$ (order 0.976). Restart differences were zero at recorded precision.\\ \addlinespace[4pt]
Periodic shear\newline 3 segments &
$64^3$, 32, 64 and 128 steps to $\ln 2$. Compare slip with Eq.~\eqref{eq:vv-shear}. &
Orders 1.0047 and 1.0024. Six scalar diagnostics agreed with the discrete
recurrence to within $10^{-15}$ over 227 rows.\\ \addlinespace[4pt]
Forced flow\newline 2 segments &
$64^3$, 20 steps of $1.25\times10^{-4}$ for each viscosity pair in
Section~\ref{sec:muller}. &
Energy defects of $0.02863\%$ and $0.02267\%$ for the original and doubled
viscosities, respectively (limit $0.5\%$).\\
\bottomrule
\end{tabularx}
\end{table}

\FloatBarrier
\paragraph{Error measures in Table~\ref{tab:release-tests}}
For each R1 step halving we evaluated $E_n,E_s,Z_n,Z_s,E_w$
and $D_f$ at four common positive times. We divided
each $\ell^2$ difference by the norm of that quantity in the 160-step
run and took the RMS of the six ratios. The 16\,512 restart entries include
diagnostics, energy, enstrophy and transfer tables, with step 20 in
both segments. For shear the exact final slip amplitude is $4/7$.
For both short forced flows, the integrated input plus losses
exceeded $|\Delta E_\rho|$. With positive input powers, the test
therefore normalizes the residual of Eq.~\eqref{eq:energy-balance} as
\[
 \frac{\left|\Delta E_\rho-\int(I-D_\nu-D_f)\,dt\right|}
 {\int(I+D_\nu+D_f)\,dt}.
\]
We used trapezoidal integration. With this normalization the largest
defect in the short R1 tests was $0.07018\%$ (limit $5\%$).
The long R1 balance in Section~\ref{sec:r1} uses only the integrated
input in the denominator.

\paragraph{Trace the production builds}
Relative to version 0.1.9, the changes in the baseline
source and workflow files used for the timing comparison consist of
four diagnostic labels translated into English and one report filename. The numerical expressions and CSV
columns are unchanged. The companion's \nolinkurl{release_provenance.py}
checks the current manifest and recomputes the S4D and S4G source
digests and the S4G workflow digest. It then reverses the text changes
in memory and checks the resulting digests against the original
measurement records. This preserves the association of timings with
the builds that produced them.
\FloatBarrier

\subsection{From stored observables to comparisons}

\paragraph{Discretization and laboratory comparisons}
The instructions in \nolinkurl{VV_SUPPLEMENT.md} distinguish a
repeatable CPU test of the spatial operators from a reduction of
stored velocity differences. For the Taylor--Green test, sum the
squared differences over the eight ranks \emph{before} taking the
square root for each pair of time steps. The base-two logarithm of
the coarse-to-fine norm ratio is 3.007457. For the grid experiment,
average the transverse structure function over the three seeds at
each of the 88 separations before dividing by the digitized value.

\paragraph{Decay}
To check Table~\ref{tab:terminal} without running the solver, select
the \texttt{hvbk}, \texttt{linear} and \texttt{gm} directories under
\nolinkurl{backends/ps/inputs/s4f_v6_reference/} in the distribution.
The \texttt{binary\_sha256} entries in the three \nolinkurl{result.json}
files agree. The \nolinkurl{config.json} files are identical after
removing the friction option and its model-specific arguments from
\texttt{physics\_args}. Read \nolinkurl{diagnostics_t0_t10.csv} in each directory.
The two component energies and viscous dissipation rates are specific
to each component, whereas the friction powers already contain the
appropriate density factor. Thus the integrated prediction for the change
in $\rho_a E_a$ is $W_a=\int(P_a-2\rho_a\nu_a Z_a)\,dt$. For each
component use $|\Delta(\rho_a E_a)-W_a|$ divided by the larger absolute
term. For the total, add the signed changes and predictions separately
before taking the residual. Use trapezoidal weights on the stored times.

To obtain $X$ in Eq.~\eqref{eq:paired-work}, add
$(\rho_s/\rho)$ times \nolinkurl{friction_dissipation_rate} to
\nolinkurl{friction_power_n}. The column
\nolinkurl{friction_exchange_n_to_s} contains $X_{\rm sym}=(P_s-P_n)/2$.

\paragraph{Energy sums on the reference grid}
To check $E_w$ in Eq.~\eqref{eq:slip} and the component and cross
spectra, run the example on p.~20 of the manual from the software root.
\begin{verbatim}
python3 docs/manual/tools/check_shells.py
\end{verbatim}
At $t=10$ the diagnostic values of $E_w$ are 0.00686432724,
0.00709280366 and 0.00896301483 for HVBK, linear drag and GM,
respectively. The script compares each sum over \emph{all} shells,
including shell zero, with the volume diagnostic for $E_n$, $E_s$,
$E_w$ or $\langle\boldsymbol u_n\cdot\boldsymbol u_s\rangle/2$.
For the three stored $512^3$ decays at 21 times, the largest of the
252 absolute differences was $5.55\times10^{-17}$ on both a local
host and the Miyabi-G login node. This checks the normalization of each
spectrum on one grid. Section~\ref{sec:vv-grid} compares spectra
\emph{between} grids over a common band.

In the output directory compare \nolinkurl{paired/initial_rows.tex}
with the first three rows of
Table~\ref{tab:terminal}. The calibration record is
\nolinkurl{backends/fd4/provenance/s4c_calibration.json} in the release.
For Fig.~\ref{fig:contrast}(b), integrate the paired differences
in $P_n$ and $2\rho_n\nu_n Z_n$ separately. Divide the absolute
residual of their difference by the observed $|\rho_n\Delta E_n|$
at $t=2.5$ and 10.

\paragraph{Enstrophy contrast}
Run \verb|python3 contrast.py --source "$S"| to compare
\nolinkurl{data/decay_normal_shells.npz} with the release. Each spectrum
has 444 entries including shell zero and empty bins. To reproduce
Fig.~\ref{fig:contrast}(e), sum Eq.~\eqref{eq:shellbounds} from $J$
through the final shell in each run. A possible divergence correction
to each lower bound is at most $\langle|\nabla\cdot\boldsymbol u_n|^2
\rangle/2$, below $5\times10^{-33}$ here. Divide the paired bounds
by the positive \emph{volume} difference $\Delta Z_n$. The energy
curve uses $\Delta E_n$ in its own denominator. Use the same saved
times in both runs, not their respective peak times.

\paragraph{Comparing grids}
The six saved decays used the same executable (S4D) in the S4E
refinement study. Their command arguments and original file digests
are in \nolinkurl{grid/data/provenance.json}. For each closure the
grid size and process layout are the only changes in those arguments.
The companion includes 401 samples of each of the 15 diagnostics
and 21 spectra per run, with 444 or 888 shells including empty bins.
For the last column of Table~\ref{tab:paired-grid}, maximize
$|r_{c,1024}(q,t)-r_{c,512}(q,t)|$ over the two choices of $c$ and
all saved $t$. For Fig.~\ref{fig:contrast}(f) use only $13\le j\le64$
in both sums of Eq.~\eqref{eq:shellbounds}, retaining the full
$\Delta Z_n$ in the denominator.

\paragraph{Comparing time steps and systems}
The companion's \nolinkurl{timestep/} directory contains the
configurations, sampled data and segment timers for the twelve
$512^3$ time-step runs. The Miyabi-G baseline histories and all
63 baseline spectra match the archived reference CSVs byte for byte.
Both machines recomputed the baseline. In the output subdirectory
\nolinkurl{timestep/}, use \nolinkurl{contrasts.csv} to subtract the baseline percentage from the finer-step percentage
separately for each machine, closure, time and observable. The largest
absolute difference between the two machines' shifts is
$3.34\times10^{-13}$ percentage points. The between-system norm
ratios in \nolinkurl{between_diagnostics.csv} and
\nolinkurl{between_spectra.csv} are fractions, whereas each
system's time-step comparisons are given in percent.
The per-step timers in Section~\ref{sec:portability} use the
HVBK baseline rows of \nolinkurl{timing.csv}.

\paragraph{R1}
The R1 calculation uses the \texttt{verma} driver with the
\texttt{shells} forcing option. Its sequence is \texttt{validation},
\texttt{pilot256}, \texttt{cost512} and \texttt{r1}. The cost run
provides the first 500 steps of the $512^3$ trajectory. Continue to
steps 20\,000, 40\,000 and 60\,000. Count each shared endpoint once.
In the analysis archive, \nolinkurl{data/r1_shells.npz} contains 601 samples
at intervals of 0.09. For $[18,54]$, use samples 200 through 600
(zero based), giving half weight to the endpoints. Compute the signed
means before taking magnitudes and the median over shells. The
\texttt{E33} columns in \nolinkurl{data/fig2_reference.csv} contain the
digitized ordinates without rescaling. Compare them with
\texttt{energy}, not twice that array. The companion writes the
two parts of Table~\ref{tab:r1} to \nolinkurl{r1/r1_rows.tex}. For
the comparison with the published curves, apply the same shell-centre
weights to both spectra on shells 1--170. The resulting Reynolds
estimates for our run are 31.83 and 216.26. To recover the values
31.16 and 191.24 in the release benchmark report, use the spectral
curl and all retained modes. Both reductions appear in
\nolinkurl{r1/moments.csv}. The \nolinkurl{decay/} output contains the
laboratory comparison, the three-grid HVBK check and bounds on the
contribution from modes beyond shell 170 (see \nolinkurl{DECAY_CHECKS.md}).

\paragraph{Uniform drag}
The \texttt{muller} driver starts both viscosity cases
(\texttt{nu1x} and \texttt{nu2x}) at $t=0$. Use the common interval
$[20,35]$ for Fig.~\ref{fig:forcing}. Average the signed cross spectrum
before forming $K$ in Eq.~\eqref{eq:muller-spectra}.
To check the subsequent evolution in the baseline run, sum $E_{\rm mom}$
over shells 1--4. The values at $t=47$, 57 and 60 are 0.12062744,
0.14609370 and 0.14023221. Their successive relative changes are
$+21.1\%$ and $-4.0\%$. These are energies of the mass-averaged
velocity, not the mixture energy $E_\rho/\rho$.
See \nolinkurl{UNIFORM.md} and \nolinkurl{data/muller_low_modes.csv}.

\paragraph{Visual comparison}
The six views in Fig.~\ref{fig:q} come from frame~70 of sequences
saved every 0.1 time units in the three development runs. They use
fixed thresholds and colour ranges with reference time $t=2.5$.
The four Python modules used to calculate, update and render the
surfaces in ParaView 6.0 match the versions distributed in release
0.1.10. The article sources include the six images.

\subsection{Repeating the simulations}

See \nolinkurl{PS_RUN.md} for the Miyabi-G workflow and
\nolinkurl{BENCHMARKS.md} for the three studies that use
\texttt{benchmark configure}. Set \texttt{W} to a new path
outside the release and \texttt{CODE} to the allocation identifier.
From the companion directory run
\begin{verbatim}
python3 ps_plans.py --source "$S" --work "$W" --project "$CODE"
\end{verbatim}
Without building or submitting jobs, this plans all three closures
at $512^3$ (eight GPUs) and $1024^3$ (64 GPUs) and two layouts for
directional friction at $2048^3$. The public \texttt{ps} driver uses
S4G (Section~\ref{sec:regression}). After validation and the size-specific pilot,
benchmark both large layouts for Table~\ref{tab:timings}. Only the
256-GPU layout proceeds to restart and production at $2048^3$.
Check storage capacity. Retain the build and process grid on restart
and verify that the solver reached step 20\,000.

The time-step pairs in Fig.~\ref{fig:paired-time} require a separate
workflow. The companion's \nolinkurl{S4D_REPLAY.md} describes how
to use \nolinkurl{s4d_replay.py} to generate argument lists and
combine the two output segments per case. The user supplies the
site-specific MPI launcher, GPU assignment and batch script.
Use the S4D executable
\nolinkurl{pencil_spectral_hvbk_s4d} built from
\nolinkurl{backends/ps/} and the arguments in
\nolinkurl{timestep/cases.json}. With eight ranks, advance to
$t=5$, restart with the same executable and continue to $t=10$.
For the smaller step, double the two segment lengths from
10\,000 to 20\,000 updates each and double the diagnostic and
spectral strides to 100 and 2000. Disable VTK output. The two
segments share the sample at $t=5$; check that the two copies agree and
count it once in each series.

For a new R1 calculation, pass the cost and continuation output
directories in chronological order to \nolinkurl{compare_r1.py} to
recompute Table~\ref{tab:r1}. For the PS solver,
\nolinkurl{compare_ps.py} reports missing times, maximum absolute
differences and relative $\ell^2$ errors on the common grid.
For $1024^3$, compare with the reduced records in the companion,
not the $512^3$ reference directory in the release.

For timing, \nolinkurl{measurements.py} reads both benchmarks,
the restart trial and the accepted segments in order. Compute the
median launch time for each layout. For production divide the sum
of durations by the total update count, not the number of segments.
The timing workflow exports no VTK fields for Fig.~\ref{fig:q}.

\section*{Code and data availability}
The software and the numerical companion remain private at the time
of this preprint, pending completion of the review of third-party
reuse permissions. The source archive \nolinkurl{hvbk_v0_1_10.zip} contains the
software (version 0.1.10, BSD-3-Clause), the \emph{HVBK Technical
Manual v1.0}, test inputs, reference outputs and a record of the
Miyabi-G checks. The numerical companion in \ref{sec:recipe}
contains the reduced production data, the short-run CSV files and the
scripts for the quantitative comparisons. It distinguishes readings
digitized from published figures from the simulated data. The article
sources include the six original renderings for Fig.~\ref{fig:q}.
Full production fields and restart checkpoints are excluded.

\section*{Funding and acknowledgements}
This work was supported by JST PRESTO, Japan (grant JPMJPR23O7).
The author also acknowledges support from JSPS KAKENHI Grant Number JP22K14177,
and the Joint \mbox{Usage/Research} Center for Interdisciplinary
Large-scale Information Infrastructures \mbox{(JHPCN)}, Japan
(project jh260021). Computations used Miyabi-G and the Aquarius
subsystem of Wisteria/BDEC-01 at the Information Technology Center,
The University of Tokyo.

\section*{CRediT authorship contribution statement}
\textbf{Satori Tsuzuki:} Conceptualization, Methodology, Software,
Validation, Formal analysis, Investigation, Data curation, Visualization,
Writing -- original draft, Writing -- review \& editing, Funding acquisition.

\section*{Declaration of generative AI and AI-assisted technologies\texorpdfstring{\\}{ }in the manuscript preparation process}
The author used OpenAI's ChatGPT (6.3 Astra Pro) and Codex to help
draft, organize and edit the manuscript and to check references. The author
also used these tools to generate and revise Python code for numerical
analysis and plotting, as described in Section~\ref{sec:analysis-methods}.
The images in Fig.~\ref{fig:q} are ParaView renderings of simulated
velocity fields. All AI-assisted text was critically reviewed and
revised by the author, who takes full responsibility for the accuracy,
integrity, and originality of the final manuscript.

\begingroup\small
\raggedright
\urlstyle{same}

\endgroup

\begin{thebibliography}{99}
\interlinepenalty=10000
\bibitem{hallvinen1956}
H.E.~Hall, W.F.~Vinen,
The rotation of liquid helium II. II. The theory of mutual friction in uniformly rotating helium II,
Proc. R. Soc. Lond. A~238 (1956) 215--234.
\url{https://doi.org/10.1098/rspa.1956.0215}.

\bibitem{townsend1963}
A.A.~Townsend,
On the hydrodynamic equations for flow of liquid helium II with mutual friction,
J. Fluid Mech.~15 (1963) 262--272.
\url{https://doi.org/10.1017/S0022112063000227}.

\bibitem{gorter1949}
C.J.~Gorter, J.H.~Mellink,
On the irreversible processes in liquid helium II,
Physica~15 (1949) 285--304.
\url{https://doi.org/10.1016/0031-8914(49)90105-6}.

\bibitem{peralta2008}
C.~Peralta, A.~Melatos, M.~Giacobello, A.~Ooi,
Superfluid spherical Couette flow,
J. Fluid Mech.~609 (2008) 221--274.
\url{https://doi.org/10.1017/S002211200800236X}.

\bibitem{roche2009}
P.-E.~Roche, C.F.~Barenghi, E.~L\'ev\^eque,
Quantum turbulence at finite temperature: The two-fluids cascade,
EPL~87 (2009) 54006.
\url{https://doi.org/10.1209/0295-5075/87/54006}.

\bibitem{biferale2018}
L.~Biferale, D.~Khomenko, V.~L'vov, A.~Pomyalov, I.~Procaccia, G.~Sahoo,
Turbulent statistics and intermittency enhancement in coflowing superfluid $^4$He,
Phys. Rev. Fluids~3 (2018) 024605.
\url{https://doi.org/10.1103/PhysRevFluids.3.024605}.

\bibitem{zhang2023}
Z.~Zhang, I.~Danaila, E.~L\'ev\^eque, L.~Danaila,
Higher-order statistics and intermittency of a two-fluid Hall--Vinen--Bekharevich--Khalatnikov quantum turbulent flow,
J. Fluid Mech.~962 (2023) A22.
\url{https://doi.org/10.1017/jfm.2023.235}.

\bibitem{verma2023}
A.K.~Verma, S.~Shukla, V.~Shukla, A.~Basu, R.~Pandit,
Statistical properties of superfluid turbulence in $^4$He from the Hall--Vinen--Bekharevich--Khalatnikov model,
Phys. Rev. E~108 (2023) 045103.
\url{https://doi.org/10.1103/PhysRevE.108.045103}.
Source of digitized curves: \href{https://arxiv.org/abs/1905.01507v2}{arXiv:1905.01507v2}, Fig.~2.

\bibitem{polanco2025}
J.I.~Polanco, P.-E.~Roche, L.~Danaila, E.~L\'ev\^eque,
Disentangling temperature and Reynolds number effects in quantum turbulence,
Proc. Natl. Acad. Sci. U.S.A.~122 (2025) e2426598122.
\url{https://doi.org/10.1073/pnas.2426598122}.

\bibitem{polanco2025data}
[dataset] J.I.~Polanco, P.-E.~Roche, L.~Danaila, E.~L\'ev\^eque,
Data and scripts for ``Disentangling temperature and Reynolds-number effects in quantum turbulence'',
Zenodo (2025).
\url{https://doi.org/10.5281/zenodo.15608325}.

\bibitem{soulaine2015}
C.~Soulaine, M.~Quintard, H.~Allain, B.~Baudouy, R.~Van Weelderen,
A PISO-like algorithm to simulate superfluid helium flow with the two-fluid model,
Comput. Phys. Commun.~187 (2015) 20--28.
\url{https://doi.org/10.1016/j.cpc.2014.10.006}.
HellFOAM: \url{https://github.com/csoulain/HellFOAM} (accessed 25 December 2026).

\bibitem{rosenberg2020}
D.~Rosenberg, P.D.~Mininni, R.~Reddy, A.~Pouquet,
GPU parallelization of a hybrid pseudospectral geophysical turbulence framework using CUDA,
Atmosphere~11 (2020) 178.
\url{https://doi.org/10.3390/atmos11020178}.
GHOST: \url{https://github.com/pmininni/GHOST} (accessed 25 December 2026).

\bibitem{polancoBiot2025}
J.I.~Polanco,
Fast and accurate evaluation of Biot--Savart integrals over spatial curves in periodic domains,
SIAM J. Sci. Comput.~47 (2025) B822--B845.
\url{https://doi.org/10.1137/24M1684682}.
VortexPasta.jl: \url{https://github.com/jipolanco/VortexPasta.jl} (accessed 25 December 2026).

\bibitem{galantucci2020}
L.~Galantucci, A.W.~Baggaley, C.F.~Barenghi, G.~Krstulovic,
A new self-consistent approach of quantum turbulence in superfluid helium,
Eur. Phys. J. Plus~135 (2020) 547.
\url{https://doi.org/10.1140/epjp/s13360-020-00543-0}.

\bibitem{kobayashi2024}
H.~Kobayashi, S.~Yui, M.~Tsubota,
Influence of different mutual friction models on two-way coupled quantized vortices and normal fluid in superfluid $^4$He,
Phys. Rev. Fluids~9 (2024) 104605.
\url{https://doi.org/10.1103/PhysRevFluids.9.104605}.

\bibitem{lvov2018}
V.S.~L'vov, A.~Pomyalov,
Theory of energy spectra in superfluid $^4$He counterflow turbulence,
Phys. Rev. B~97 (2018) 214513.
\url{https://doi.org/10.1103/PhysRevB.97.214513}.

\bibitem{muller2022}
N.P.~M\"uller, Y.~Tang, W.~Guo, G.~Krstulovic,
Velocity circulation intermittency in finite-temperature turbulent superfluid helium,
Phys. Rev. Fluids~7 (2022) 104604.
\url{https://doi.org/10.1103/PhysRevFluids.7.104604}.
Source of digitized curves: \href{https://arxiv.org/abs/2204.12999v1}{arXiv:2204.12999v1}, Fig.~5.

\bibitem{verstappen2003}
R.W.C.P.~Verstappen, A.E.P.~Veldman,
Symmetry-preserving discretization of turbulent flow,
J. Comput. Phys.~187 (2003) 343--368.
\url{https://doi.org/10.1016/S0021-9991(03)00126-8}.

\bibitem{varga2018}
E.~Varga, J.~Gao, W.~Guo, L.~Skrbek,
Intermittency enhancement in quantum turbulence in superfluid $^4$He,
Phys. Rev. Fluids~3 (2018) 094601.
\url{https://doi.org/10.1103/PhysRevFluids.3.094601}.
Source of digitized markers: \href{https://arxiv.org/abs/1806.11353v1}{arXiv:1806.11353v1}, Figs.~3(a) and~4(a).

\bibitem{oliver2014}
T.A.~Oliver, N.~Malaya, R.~Ulerich, R.D.~Moser,
Estimating uncertainties in statistics computed from direct numerical simulation,
Phys. Fluids~26 (2014) 035101.
\url{https://doi.org/10.1063/1.4866813}.

\bibitem{rezaeiravesh2025}
S.~Rezaeiravesh, C.~Gscheidle, A.~Peplinski, J.~Garcke, P.~Schlatter,
In-situ estimation of time-averaging uncertainties in turbulent flow simulations,
Comput. Methods Appl. Mech. Eng.~433 (2025) 117511.
\url{https://doi.org/10.1016/j.cma.2024.117511}.

\bibitem{biferale2019}
L.~Biferale, D.~Khomenko, V.S.~L'vov, A.~Pomyalov, I.~Procaccia, G.~Sahoo,
Strong anisotropy of superfluid $^4$He counterflow turbulence,
Phys. Rev. B~100 (2019) 134515.
\url{https://doi.org/10.1103/PhysRevB.100.134515}.

\bibitem{polanco2020}
J.I.~Polanco, G.~Krstulovic,
Counterflow-induced inverse energy cascade in three-dimensional superfluid turbulence,
Phys. Rev. Lett.~125 (2020) 254504.
\url{https://doi.org/10.1103/PhysRevLett.125.254504}.

\end{thebibliography}
\end{document}